\documentclass[preprint,review,12pt,number,sort&compress]{elsarticle}

\usepackage{amsmath,amssymb}
\usepackage{graphicx}
\usepackage{booktabs,array,longtable,multirow}
\usepackage[hidelinks]{hyperref}
\usepackage{url}

\graphicspath{{figures/}}
\newcommand{\alloy}{\ensuremath{\mathrm{TlBi}(\mathrm{S}_{1-x}\mathrm{Se}_x)_2}}
\newcommand{\tlbis}{TlBiS$_2$}
\newcommand{\tlbise}{TlBiSe$_2$}
\newcommand{\R}{\mathbf{R}}
\providecommand{\PaperBDOI}{10.5281/zenodo.24952530}

\journal{Optics \& Laser Technology}

\begin{document}

\begin{frontmatter}

\title{Composition-coded two-line detection at 1310 and 1550\,nm: design theory, benchmarks and the conditions for a thin-film \texorpdfstring{\alloy{}}{TlBi(S1-xSex)2} pixel pair}

\author[aff1]{Mohammad Hossein Amirkhani\fnref{o1}}
\ead{Mohammad.H.Amirkhani@gmail.com}
\author[aff2]{Zahra Raeisdanaei\fnref{o2}}
\ead{Raeisdanaei.Z@gmail.com}
\author[aff1]{Amirhossein Ahmadkhan Kordbacheh\corref{cor1}\fnref{o3}}
\ead{AKordbacheh@iust.ac.ir}
\cortext[cor1]{Corresponding author.}
\fntext[o1]{ORCID: 0009-0008-0459-6813}
\fntext[o2]{ORCID: 0009-0002-2655-3941}
\fntext[o3]{ORCID: 0000-0002-3888-0731}
\affiliation[aff1]{organization={Department of Physics, Iran University of Science and Technology},
            city={Tehran},
            country={Iran}}
\affiliation[aff2]{organization={Department of Physics, University of Tehran},
            city={Tehran},
            country={Iran}}

\begin{abstract}
Separating the powers of two known lines with two broadband pixels requires pixels whose responses differ in shape. We show that for any two-pixel response matrix the condition number obeys $\kappa_2\geq\coth(|\Delta|/4)$, where $\Delta$ is the difference between the pixels' log responsivity ratios, and that in bare thin films $\Delta$ is set by material dispersion rather than interference. A composition-tunable interband band in \alloy{}, which moves from 1407\,nm at $x=0$ to about 1548\,nm for $x\geq0.45$, gives $|\Delta|$ up to 1.23, against at most 0.27 for two pixels of one composition. With at most 100\,nm of absorber per pixel, the best pair reaches a worst-case minimum singular value of 0.147\,A\,W$^{-1}$: four times the best single-composition pair and eight to ten times a Ge/InGaAs pair. The advantage persists to a 1\,$\mu$m budget; a tensile Ge-on-Si/InGaAs pair overtakes it only at 3\,$\mu$m, and a resonant cavity removes the need for two compositions. Drift--diffusion simulations of a 100\,nm \tlbis{}\,/\,43\,nm $x=0.50$ pair give $\kappa_2=3.79$ and a 95th-percentile power error of 2.13\,\% [2.05, 2.22], against 7.47\,\% for one composition. Coupling optics and electronics with realistic doping, readout, temperature and source drift sets the conditions for a working device: optical constants measured before the compositions are fixed, net doping below $10^{17}$\,cm$^{-3}$, wider gaps in both films, temperature within $\pm$5\,K of calibration, and calibration with the actual sources. With gaps of 0.25 and 0.35\,eV the pair reaches $2$--$4\times10^{9}$\,Jones and 0.3\,\% error at 10\,kHz.
\end{abstract}

\begin{keyword}
Short-wave infrared photodetector \sep Wavelength discrimination \sep Computational spectral sensing \sep Condition number \sep Chalcogenide alloy \sep Transfer-matrix method \sep Drift--diffusion simulation
\end{keyword}

\end{frontmatter}


\section{Introduction}
\label{sec:intro}

Many short-wave infrared (SWIR) measurements need the power in two known lines rather than a spectrum. A bidirectional fibre link carries 1310\,nm in one direction and 1550\,nm in the other, and a tap monitor only has to report how much power sits in each band; two-colour pyrometry and dual-laser illumination pose the same problem. The established solutions are a dichroic splitter in front of two InGaAs photodiodes, two photodiodes behind band-pass filters, or a wavelength-selective epitaxial diode. A quaternary InGaAsP photodiode, for example, responds at 1300\,nm with 0.8\,A\,W$^{-1}$ while suppressing 1550\,nm to 0.001\,A\,W$^{-1}$~\cite{WDMpd}. In silicon, junctions buried at two depths~\cite{Feruglio2008} and pairs of Si and SiGe diodes discriminate colours without filters, because materials with different gaps differ in spectral sensitivity.

Computational photodetectors generalise this idea: a set of detectors with overlapping but different responses is inverted to recover the input~\cite{ECOS,Wang2024,Tunnel2024}. For two known lines the problem reduces to a $2\times2$ response matrix $\R$, and the accuracy is governed by how far $\R$ is from singular. A single broadband detector, such as a Ge$^+$-implanted silicon monitor~\cite{Niu2025}, supplies one equation only. Resonant cavities sharpen the spectral response of thin absorbers~\cite{UnluStrite,Kishino1991} and offer another way to make two pixels differ.

What has been missing is a quantitative answer to three questions. How different must two responses be? Which physical lever (composition, thickness or a cavity) delivers that difference under the constraints of a deposited thin film? And what does a real material add once leakage, doping, readout, temperature and source drift are included? This paper answers them. Section~\ref{sec:theory} derives a closed-form bound on the condition number in terms of a single contrast parameter and separates its material and interference contributions. Section~\ref{sec:results} applies the theory to \alloy{}, a continuous solid solution studied mainly for its composition-tuned band inversion~\cite{Xu2011,Sato2011,Souma2012}, whose strong bulk interband absorption shifts across the SWIR with selenium content. The alloy is compared with Ge, InGaAs and a commercial InGaAsP/InGaAs pair under the same thickness budget. A device model with realistic doping, contacts and readout then identifies the conditions under which the thin-film pair is useful and the rules that follow for any composition-coded detector. Surface states play no role. Every number, table and figure regenerates from an open deposit~\cite{Deposit}.

\section{Theory of two-line discrimination}
\label{sec:theory}

Two pixels $A$ and $B$ illuminated by the same two lines produce currents $\mathbf I=\R\mathbf P+\boldsymbol\eta$, where the rows $\mathbf r_A$, $\mathbf r_B$ of $\R$ are the responsivities of each pixel at $\lambda_1=1310$\,nm and $\lambda_2=1550$\,nm. Write $\rho_i=R_{i1}/R_{i2}$ for the spectral ratio of pixel $i$ and define the contrast
\begin{equation}
\Delta=\ln\rho_A-\ln\rho_B .
\label{eq:delta}
\end{equation}
Each row points at an angle $\phi_i=\arctan(1/\rho_i)$ in the first quadrant, and the angle between the rows is $\theta=|\phi_A-\phi_B|$. For a fixed $\theta$ the condition number of a $2\times2$ matrix is smallest when the rows have equal norm, giving $\kappa_2=\cot(\theta/2)$. For a fixed $\Delta$, $\theta$ is largest when the rows lie symmetrically about the diagonal ($\rho_A\rho_B=1$), where $\theta_{\max}=2\arctan e^{|\Delta|/2}-\pi/2$. Combining the two,
\begin{equation}
\kappa_2\;\geq\;\coth\!\left(\frac{|\Delta|}{4}\right)
\label{eq:bound}
\end{equation}
for every non-negative response matrix. The bound depends only on the spectral shapes; absolute responsivity scales the minimum singular value $\sigma_{\min}$, which sets the absolute noise amplification. A pair with $|\Delta|=1$ cannot do better than $\kappa_2=4.08$, and $\kappa_2\leq2$ requires $|\Delta|\geq2.2$.

For a film thinner than its absorption length the absorptance is approximately proportional to the absorption coefficient times a field-intensity factor set by interference. The contrast therefore splits into a material part and an interference remainder,
\begin{equation}
\Delta=\underbrace{\ln\frac{\alpha_A(\lambda_1)}{\alpha_A(\lambda_2)}-\ln\frac{\alpha_B(\lambda_1)}{\alpha_B(\lambda_2)}}_{\Delta_{\rm mat}}\;+\;\Delta_{\rm int},
\label{eq:split}
\end{equation}
where $\alpha=4\pi k/\lambda$. Two pixels of the same material have $\Delta_{\rm mat}=0$ and must rely on $\Delta_{\rm int}$, which grows with the optical thickness of the film and becomes large inside a resonant cavity. Two compositions can supply $\Delta_{\rm mat}$ in films too thin for interference to matter. The useful design space is therefore defined by a thickness budget: the thinner the film, the more the discrimination must come from the material. This is the regime of monolithically deposited thin films, where a small volume also limits thermal generation (Section~\ref{sec:leakage}).

\section{Methods}
\label{sec:methods}

\begin{figure}[!htbp]
\centering
\includegraphics[width=\textwidth]{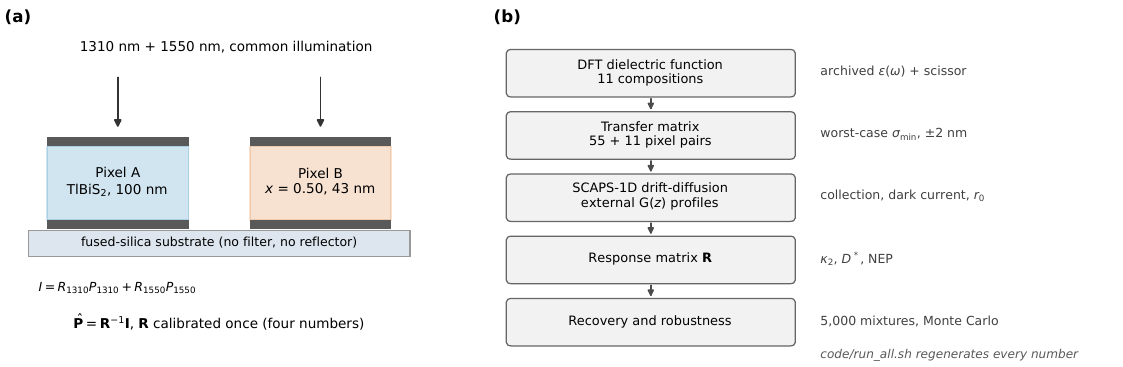}
\caption{(a) Two independently read alloy pixels share one illumination and a bare fused-silica substrate; the currents $\mathbf I$ are inverted with a calibrated matrix $\R$. (b) Modelling pipeline. Each box is one script of the open deposit; \texttt{run\_all.sh} executes the chain and regenerates every derived number, table and figure.}
\label{fig:concept}
\end{figure}

\subsection{Optical constants, gap anchoring and validation}
\label{sec:optics}

The optical input consists of PBE+spin--orbit dielectric tensors for eleven compositions, $x=0$, 0.20, 0.35, 0.40, 0.45, 0.50, 0.55, 0.60, 0.65, 0.80 and 1.00, computed with Quantum ESPRESSO~\cite{Giannozzi2009} in the virtual-crystal approximation (Section~S1)~\cite{Deposit}. For each composition we remove the intraband weight below the PBE onset, shift $\varepsilon_2$ rigidly by $\Delta_{\rm sc}=E_g^{\rm ref}-E_g^{\rm PBE}$ and recover $\varepsilon_1$ by a Kramers--Kronig transform. The reference gaps are anchored to experiment: 0.15\,eV for \tlbis{}, the optical gap of chemically deposited films~\cite{Estrella2002}, and 0.35\,eV for \tlbise{}, the bulk gap from photoemission~\cite{Sato2010,Kuroda2010}, interpolated linearly. The underlying PBE+SOC band structures keep the same band order at every composition, so a linear scissor is the form consistent with these spectra. Single crystals instead show a gap that nearly closes near $x\approx0.5$~\cite{Xu2011,Sato2011,LeMardele2023}, so we treat the anchoring as an uncertainty: the full screen is repeated for four alternative anchor sets (film gaps at both ends~\cite{Mitsas1992}, $\pm$50\,meV, and the crystal V shape; Table~S2).

Two further uncertainties of the computed optics are tested explicitly. The virtual-crystal approximation contains no alloy disorder, so we convolve $\varepsilon_2$ with Gaussians of 25--100\,meV. PBE also compresses the interband energy scale: the main $\varepsilon_2$ peak of $x=0.50$ lies at 1.95\,eV, whereas room-temperature ellipsometry of TlBiSSe crystals places it near 2.5\,eV~\cite{LeMardele2023}. We therefore also stretch the spectrum above the gap, $E\rightarrow E_g+s(E-E_g)$, with $s=1.15$ and 1.3; $s=1.3$ reproduces the measured peak position. The same measurement provides a direct check of the low-energy optics: the reflectance of TlBiSSe is nearly flat at about 0.4 between 0.25 and 0.8\,eV, and the high-frequency permittivity is 24.6--28.4~\cite{LeMardele2023}. The computed $x=0.50$ constants give a mean reflectance of 0.43 (0.39--0.50) in the same range and $\varepsilon_1=25.6$ at 0.3\,eV ($27.4$ at $x=0.55$).

\alloy{} is uniaxial. With the $c$ axis along the film normal, normal incidence probes the ordinary constants; oblique incidence uses the uniaxial transfer matrix~\cite{Yeh} (Section~S1).

\subsection{Optics of films, contacts and cavities}
\label{sec:tmm}

Each pixel is a coherent film on semi-infinite fused silica (Malitson dispersion~\cite{Malitson}). Layer absorptances follow from the Poynting-flux difference across each layer~\cite{Byrnes}, and the unity-collection responsivity is $R^{\rm opt}_{ij}=(q\lambda_j/hc)\,a(x_i,d_i,\lambda_j)$. For each of the 55 composition pairs both thicknesses are optimised on a 1\,nm grid from 10 to 100\,nm to maximise the worst-case $\sigma_{\min}$ under $\pm2$\,nm thickness errors; the eleven same-composition pairs define the control. Three extensions use the same multilayer solver, which reproduces the single-film screen to machine precision. First, transparent contacts: the absorber is placed between two ITO layers of 10--50\,nm with measured optical constants~\cite{Minenkov2024}. Second, cavities: the film sits on a lossless silica spacer of 0--600\,nm over an ideal mirror, with either one spacer shared by both pixels or one spacer per pixel. Third, benchmarks: Ge on Si (ellipsometric constants~\cite{Nunley2016}, and a variant with $\alpha_{1550}=1100$\,cm$^{-1}$ representative of tensile Ge-on-Si~\cite{Liu2025Ge}) and In$_{0.53}$Ga$_{0.47}$As on InP~\cite{Adachi1989}, with thicknesses up to 3\,$\mu$m and $\pm2$\,\% errors. Substrate indices for Si follow Ref.~\cite{Green2008}.

\subsection{Drift--diffusion model}
\label{sec:scaps}

SCAPS-1D 3.3.12~\cite{SCAPS} solves the Poisson and drift--diffusion equations for each pixel, an alloy layer between carrier-selective contacts, using the depth-resolved generation profile from the optical calculation. Table~\ref{tab:inputs} lists the composition-dependent inputs. The static permittivity is $\varepsilon_{0,zz}$ because fields and currents run along $c$. With the baseline net donor density of $10^{16}$\,cm$^{-3}$ the films are intrinsic ($n_i=3.8$--$5.5\times10^{16}$\,cm$^{-3}$), so band bending is set by the contacts, whose work functions sit 40\,meV from the band edges of each alloy; the uncertainty of the electron affinity therefore does not affect the currents. As-grown \tlbise{} is degenerately n-type, with $(0.6$--$4.5)\times10^{19}$\,cm$^{-3}$ in crystals~\cite{Eguchi2015} and $(2.9$--$5.6)\times10^{19}$\,cm$^{-3}$ in TlBiSSe~\cite{LeMardele2023}, but the carrier density can be lowered to the bulk-insulating regime by adjusting the Tl:Bi ratio~\cite{Eguchi2014,LeMardele2023}. The baseline therefore represents a compensated film, and a new series covers $N_D=10^{16}$--$10^{19}$\,cm$^{-3}$. Recombination includes midgap SRH capture ($10^{15}$\,cm$^{-3}$), radiative recombination ($10^{-10}$\,cm$^3$\,s$^{-1}$) and Auger recombination ($10^{-27}$\,cm$^6$\,s$^{-1}$~\cite{Rogalski}). Mobilities are 25/5\,cm$^2$\,V$^{-1}$\,s$^{-1}$; the bulk-crystal value of 1450\,cm$^2$\,V$^{-1}$\,s$^{-1}$~\cite{Eguchi2015} changes the responsivity by 0.04\,\% and the leakage not at all, because even 25\,cm$^2$\,V$^{-1}$\,s$^{-1}$ gives a diffusion length 25--60 times the film thickness.

Responsivities are taken at 0\,V from 1\,W\,m$^{-2}$ probes; they are linear to $3\times10^{-7}$ up to 100\,W\,m$^{-2}$ and change by less than 0.1\,\% at $-0.1$\,V. The resistance--area product $r_0$ is the inverse slope within $\pm0.1$\,mV of 0\,V, and the leakage is evaluated at $-0.1$\,V together with its SRH, radiative and Auger parts. For a gap-consistent device the scissor and the electrical gap must move together: we combine the optics rebuilt for each gap with the dark current and $r_0$ of the matching SCAPS gap series (Table~S7). With Auger recombination off, the run chain reproduces the archived simulations to $4\times10^{-8}$\,A\,W$^{-1}$ in responsivity. Table~\ref{tab:assumptions} lists every input with its tested range and influence.

\begin{table*}[!htbp]
\centering
\caption{Composition-dependent inputs of the modelled pixels at 300\,K.}
\label{tab:inputs}
\footnotesize
\setlength{\tabcolsep}{3.5pt}
\begin{tabular}{llllllll}
\toprule
$x$ & $d$ (nm) & $E_g$ (eV) & $\chi$ (eV) & $\varepsilon_{0,zz}$ & $N_C$ (cm$^{-3}$) & $N_V$ (cm$^{-3}$) & $n_i$ (cm$^{-3}$) \\
\midrule
0.00 & 100 & 0.150 & 3.430 & 78.30 & $8.52\times10^{17}$ & $1.17\times10^{18}$ & $5.5\times10^{16}$ \\
0.40 & 37 & 0.230 & 3.446$^\dagger$ & 77.63$^\dagger$ & $2.95\times10^{18}$ & $5.23\times10^{18}$ & $4.6\times10^{16}$ \\
0.45 & 53, 100 & 0.240 & 3.448$^\dagger$ & 78.17$^\dagger$ & $3.20\times10^{18}$ & $5.65\times10^{18}$ & $4.1\times10^{16}$ \\
0.50 & 43 & 0.250 & 3.450 & 78.70 & $3.54\times10^{18}$ & $6.63\times10^{18}$ & $3.8\times10^{16}$ \\
\bottomrule
\end{tabular}
\par\smallskip
\begin{minipage}{0.97\linewidth}\scriptsize $E_g$: literature-anchored reference gap (Section~2.1). $\chi$: half-Tl-terminated slab line-up. $\varepsilon_{0,zz}$: density-functional perturbation theory. $^\dagger$Linearly interpolated ($\chi$ between $x=0$ and 0.50, $\varepsilon_{0,zz}$ between 0.35 and 0.50). $N_C,N_V$: density-of-states masses from the PBE+SOC band curvature. $n_i=\sqrt{N_CN_V}\exp(-E_g/2k_BT)$.\end{minipage}
\end{table*}

\begin{table*}[!htbp]
\centering
\caption{Model inputs, their status and their measured influence on pixel B ($x=0.50$, 43\,nm) or on the pair.}
\label{tab:assumptions}
\scriptsize
\setlength{\tabcolsep}{3pt}
\begin{tabular}{>{\raggedright\arraybackslash}p{0.2\linewidth}>{\raggedright\arraybackslash}p{0.16\linewidth}>{\raggedright\arraybackslash}p{0.15\linewidth}>{\raggedright\arraybackslash}p{0.13\linewidth}>{\raggedright\arraybackslash}p{0.12\linewidth}>{\raggedright\arraybackslash}p{0.13\linewidth}}
\toprule
Quantity & Baseline & Status & Range tested & $J_{\rm d}/J_{\rm d}^{\rm base}$ & Effect on $\mathbf{R}$ \\
\midrule
Auger coefficient $C_n=C_p$ & $10^{-27}$ cm$^6$\,s$^{-1}$ & assumption & $0$--$10^{-26}$ & 0.45--5.92 & $-0.29$ \\
Mobility $\mu_n/\mu_p$ & 25/5 cm$^2$\,V$^{-1}$\,s$^{-1}$ & assumption & 1450/290 & 1.000 & $+0.04$ \\
Midgap trap density $N_t$ & $10^{15}$ cm$^{-3}$ & assumption & $10^{14}$--$10^{16}$ & 0.84--2.56 & $-0.03$ \\
Net donor density $N_D$ & $10^{16}$ cm$^{-3}$ & compensated film (Section~3.3) & $10^{16}$--$10^{19}$ & 0.99--7.2 & $-31.49$ \\
Contact barriers & 40 meV & assumption & 20--60 meV & $\times$1.10 ($x=0.45$) & $<0.01$ \\
Temperature (electrical) & 300 K & operating point & 250--350 K & 0.090--8.2 & $-0.08$ \\
$dE_g/dT$ (optical) & 0 & bracket & $\pm$0.5 meV\,K$^{-1}$ & -- & p95 3.2--3.4\,\% at $\pm$5 K \\
Band gap $E_g$ (coupled optics) & 0.15 / 0.25 eV & literature anchors & 0.10--0.40 eV & Fig.~6(d) & Fig.~6(d) \\
PBE energy scale $s$ & 1 & calibrated to 2.5 eV peak & 1--1.3 & optics only & advantage 4.1--4.3$\times$ \\
Alloy disorder broadening & 0 (VCA) & assumption & 0--100 meV & optics only & advantage 1.9--4.2$\times$ \\
Contacts & ideal, transparent & idealisation & ITO 10--50 nm & -- & $\kappa_2$ 3.99 (20 nm) \\
Radiative coefficient $B$ & $10^{-10}$ cm$^3$\,s$^{-1}$ & assumption & -- & -- & -- \\
Pixel area & $10^{-4}$ cm$^2$ & design choice & -- & -- & -- \\
\bottomrule
\end{tabular}
\par\smallskip
\begin{minipage}{0.97\linewidth}\scriptsize Leakage at $-0.10$\,V relative to the baseline; responsivity change at 1550\,nm, or the stated pair-level metric. Advantage: best mixed over best same-composition worst-case $\sigma_{\min}$. All values from the logged simulations (Tables~S3 and S6).\end{minipage}
\end{table*}

\subsection{Readout, recovery and statistics}
\label{sec:recovery}

At zero bias the noise floor of a pixel is the Johnson noise of $R_0=r_0/A$, giving the detectivity $D^*_{\rm J}=R\sqrt{r_0/(4k_BT)}$~\cite{Rogalski}. Because $R_0$ is only 191 and 567\,$\Omega$ for the primary pixels, the amplifier matters. We therefore model a transimpedance stage with feedback resistor $R_f$, amplifier voltage noise $e_n$, current noise $i_n$ and input capacitance, and the pixel capacitance $C_{\rm pd}=\varepsilon_0\varepsilon_{0,zz}A/d$ (69 and 162\,pF). The current-noise density
\begin{equation}
i^2(f)=\frac{4k_BT}{R_0}+\frac{4k_BT}{R_f}+i_n^2+e_n^2\left[\left(\frac{1}{R_0}+\frac{1}{R_f}\right)^2+(2\pi fC)^2\right]
\label{eq:noise}
\end{equation}
is integrated over the bandwidth for three amplifier classes~\cite{Graeme1996} (Table~S9). The powers follow from $\widehat{\mathbf P}=\R^{-1}\mathbf I$. We draw 5,000 mixtures with total power from 0.25 to 2\,$\mu$W and every split between the lines, add 1\,nA rms noise per pixel, and report the per-line RMSE and the 95th percentile (p95) of $\|\widehat{\mathbf P}-\mathbf P\|_2/(P_{1310}+P_{1550})$. Intervals cover 200 independent noise draws and, separately, a bootstrap over the mixtures. Three designs are followed throughout: the primary pair (\tlbis{}, 100\,nm / $x=0.50$, 43\,nm), a comparison pair ($x=0.40$, 37\,nm) and the best same-composition control ($x=0.45$ at 53 and 100\,nm).

\subsection{Robustness analyses and reproducibility}
\label{sec:methods-robust}

Fabrication variation is propagated with 2,000 Monte Carlo devices (composition $\sigma_x=0.01$, thickness 2\,\%, gap 20\,meV, $n$ 1\,\%, $k$ 3\,\%) and a worst-case grid. Oblique incidence, symmetric crosstalk, temperature and source detuning are evaluated with the matrix calibrated once and recalibrated. Temperature enters twice: through SCAPS runs at 250--350\,K, and through a shift of the optical gap with $|dE_g/dT|$ of 0.1--0.5\,meV\,K$^{-1}$~\cite{Varshni1967}, a bracket for which no measured coefficient exists. All 70 new device simulations are listed in Tables~S3 and S6 with their run identifiers, and a single script regenerates all derived files byte for byte~\cite{Deposit}.

\section{Results}
\label{sec:results}

\subsection{Origin of the spectral contrast}
\label{sec:mechanism}

\begin{figure}[!htbp]
\centering
\includegraphics[width=\textwidth]{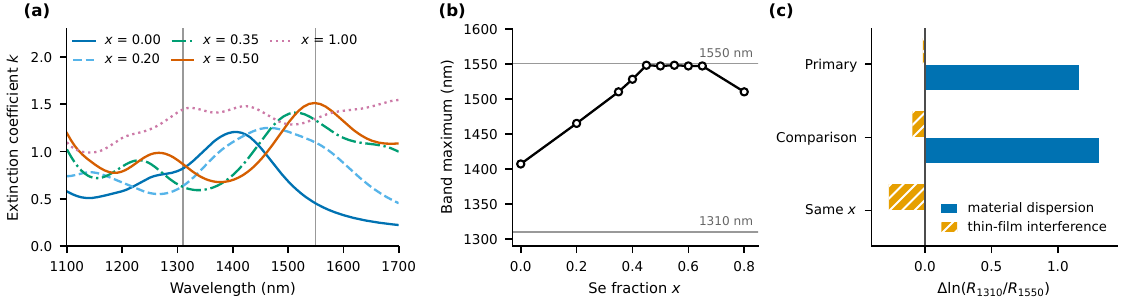}
\caption{Contrast mechanism. (a) Extinction coefficient for selected compositions; vertical lines mark the target wavelengths. (b) Wavelength of the interband absorption maximum versus Se fraction. (c) Decomposition of $\Delta$ (Eq.~\ref{eq:split}) into material dispersion and the thin-film remainder.}
\label{fig:mechanism}
\end{figure}

Every composition has a strong interband band in the SWIR with a peak extinction coefficient between 1.2 and 1.55 (Fig.~\ref{fig:mechanism}(a)). In \tlbis{} the band peaks at 1407\,nm; selenium pushes it to 1465\,nm at $x=0.20$, 1510\,nm at $x=0.35$ and about 1548\,nm for $x$ between 0.45 and 0.65 (Fig.~\ref{fig:mechanism}(b)). At $x=0$ the extinction coefficient is 0.82 at 1310\,nm and 0.45 at 1550\,nm; at $x=0.50$ it is 0.87 and 1.51. For the primary pair $\Delta=1.141$, of which $\Delta_{\rm mat}=1.158$ and $\Delta_{\rm int}=-0.017$ (Fig.~\ref{fig:mechanism}(c)): material dispersion supplies the whole contrast and interference slightly reduces it. The best same-composition pair reaches $|\Delta|=0.272$ from interference alone.

\subsection{The bound, the thickness budget and other materials}
\label{sec:theoryresults}

\begin{figure}[!htbp]
\centering
\includegraphics[width=\textwidth]{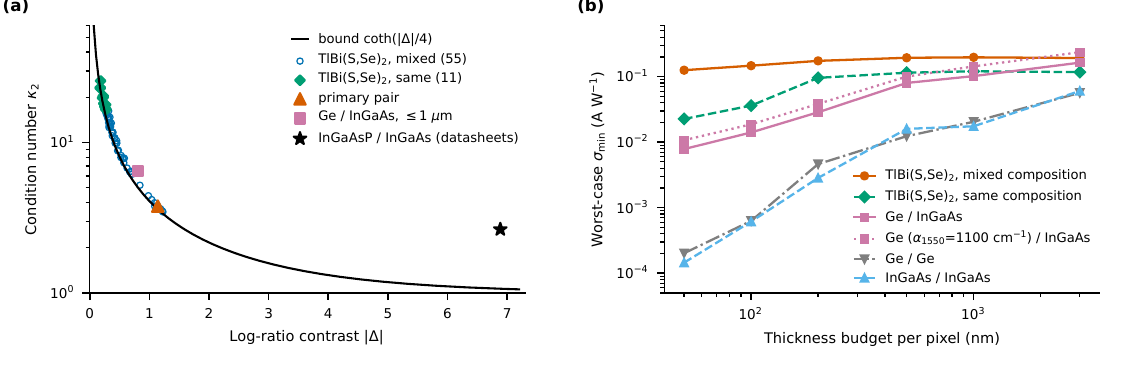}
\caption{(a) Condition number versus contrast $|\Delta|$ for all 66 optimised \alloy{} pairs, a Ge/InGaAs pair and a commercial InGaAsP/InGaAs pair, with the bound of Eq.~(\ref{eq:bound}). (b) Best worst-case $\sigma_{\min}$ versus the thickness allowed per pixel ($\pm$2\,\% errors, unity collection).}
\label{fig:theory}
\end{figure}

All 66 optimised \alloy{} pairs lie on or above the bound of Eq.~(\ref{eq:bound}) (Fig.~\ref{fig:theory}(a)). The mixed pairs span $|\Delta|=0.23$--1.23 and the same-composition pairs at most 0.27, which caps them at $\kappa_2\geq14.7$; the primary pair ($\kappa_2=3.78$ at unity collection) lies within 5\,\% of the bound for its contrast of 1.141. The commercial epitaxial pair, InGaAsP with 0.8/0.001\,A\,W$^{-1}$ next to an InGaAs PIN diode, reaches $|\Delta|=6.9$; its $\kappa_2=2.65$ is limited by the unequal row norms rather than by contrast.

The thickness budget decides which system wins (Fig.~\ref{fig:theory}(b), Table~\ref{tab:benchmark}). With at most 100\,nm per pixel the best \alloy{} pair reaches $\sigma_{\min}=0.147$\,A\,W$^{-1}$, against 0.036 for one composition, 0.014--0.019 for Ge/InGaAs and below $10^{-3}$ for single-material Ge or InGaAs pairs. Ge absorbs too weakly at 1550\,nm, and InGaAs too uniformly, for 100\,nm films to separate the lines. The \alloy{} advantage persists to a 1\,$\mu$m budget (0.197 against 0.102--0.143\,A\,W$^{-1}$ for Ge/InGaAs). At a 3\,$\mu$m budget tensile Ge-on-Si paired with InGaAs overtakes it (0.236 against 0.192\,A\,W$^{-1}$), whereas the Ge/InGaAs pair with ellipsometric constants still does not (0.163), and epitaxial quaternary/InGaAs pairs remain far better at any thickness. The ratio of mixed to single-composition \alloy{} pairs falls from 4.1 at 100\,nm to 1.6 at 1\,$\mu$m, because thicker films give interference more room. Composition coding is therefore most valuable exactly where films are thinnest.

\begin{table*}[!htbp]
\centering
\caption{Two-line discrimination by material system under a thickness budget per pixel.}
\label{tab:benchmark}
\footnotesize
\setlength{\tabcolsep}{3pt}
\begin{tabular}{>{\raggedright\arraybackslash}p{0.36\linewidth}llll}
\toprule
Pixel pair & Basis & $\leq$100\,nm & $\leq$1\,$\mu$m & $\leq$3\,$\mu$m \\
\midrule
TlBi(S,Se)$_2$, two compositions & computed & 0.147 (3.5) & 0.197 (5.1) & 0.192 (5.2) \\
TlBi(S,Se)$_2$, one composition & computed & 0.036 (16.5) & 0.121 (9.5) & 0.117 (9.8) \\
Ge / In$_{0.53}$Ga$_{0.47}$As & computed & 0.014 (6.6) & 0.102 (6.4) & 0.163 (6.7) \\
Ge (strained) / In$_{0.53}$Ga$_{0.47}$As & computed & 0.019 (4.8) & 0.143 (4.5) & 0.236 (4.5) \\
Ge / Ge & computed & 0.001 (84.8) & 0.020 (20.5) & 0.057 (12.5) \\
InGaAs / InGaAs & computed & 0.001 (147.9) & 0.017 (28.0) & 0.060 (17.0) \\
InGaAsP (1A391) / InGaAs PIN (G12180) \cite{WDMpd,Hamamatsu} & datasheets & -- & -- & 0.576 (2.6) \\
\bottomrule
\end{tabular}
\par\smallskip
\begin{minipage}{0.97\linewidth}\scriptsize Worst-case $\sigma_{\min}$ in A\,W$^{-1}$ (unity collection, $\pm$2\,\% thickness errors) with $\kappa_2$ in brackets. TlBi(S,Se)$_2$ on fused silica; Ge on Si (Nunley et al.\ ellipsometry, or $\alpha_{1550}=1100$\,cm$^{-1}$ for tensile Ge-on-Si); InGaAs on InP (Adachi model). Datasheet pair: 0.8/0.001 and 0.9/1.1\,A\,W$^{-1}$ at 1310/1550\,nm, epitaxial on InP. Detectivity: InGaAs PIN $6.3\times10^{12}$ Jones; this work $3.1\times10^{8}$--$7.1\times10^{8}$ Jones (Johnson limit, 300\,K).\end{minipage}
\end{table*}

\subsection{Composition screen, gap anchors and the optical energy scale}
\label{sec:screen}

\begin{figure}[!htbp]
\centering
\includegraphics[width=\textwidth]{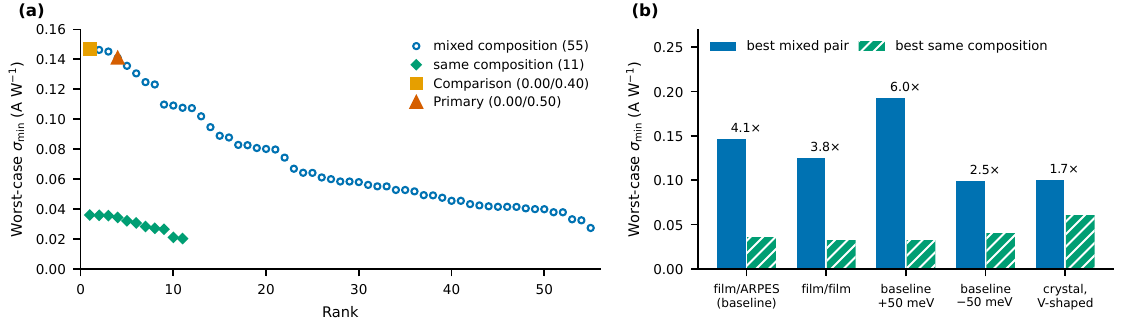}
\caption{(a) Worst-case minimum singular value of the unity-collection response matrix for all 55 mixed and 11 same-composition pairs, ranked. (b) Best mixed and best same-composition pair for five gap-anchor sets (Table~S2); labels give the ratio.}
\label{fig:screen}
\end{figure}

In the bare-film screen 52 of the 55 mixed pairs exceed the best same-composition pair (Fig.~\ref{fig:screen}(a)). The top pair, \tlbis{} with $x=0.40$, reaches 0.147\,A\,W$^{-1}$; the primary $x=0.50$ partner, whose permittivity and affinity are computed rather than interpolated, ranks fourth at 0.141\,A\,W$^{-1}$. With both pixels fixed at 100\,nm, the best mixed pair still reaches 3.6 times the control, so composition alone is sufficient.

The advantage survives every optical uncertainty tested (Fig.~\ref{fig:realism}(b), Table~S10): 1.65--6.0 times for the five anchor sets, 3.6 times for 50\,meV of disorder broadening, 1.9 times for 100\,meV, and 4.2--4.3 times when the PBE energy scale is stretched to reproduce the measured interband peak. The identity of the best pair does not survive. The stretch moves the bands to shorter wavelengths (to 1126\,nm at $x=0$ and 1448\,nm at $x=0.50$ for $s=1.3$), the best pair becomes $x=0.20/1.00$, and the primary pair drops to rank 50. Choosing one design that maximises the worst case over all 15 anchor and stretch scenarios gives only $\sigma_{\min}=0.025$\,A\,W$^{-1}$, no better than one composition. The principle is robust; the compositions must be chosen from measured optical constants of the deposited films. This is the single most important rule for an experimental realisation (Table~\ref{tab:rules}).

\subsection{Device response and figures of merit}
\label{sec:response}

\begin{figure}[!htbp]
\centering
\includegraphics[width=\textwidth]{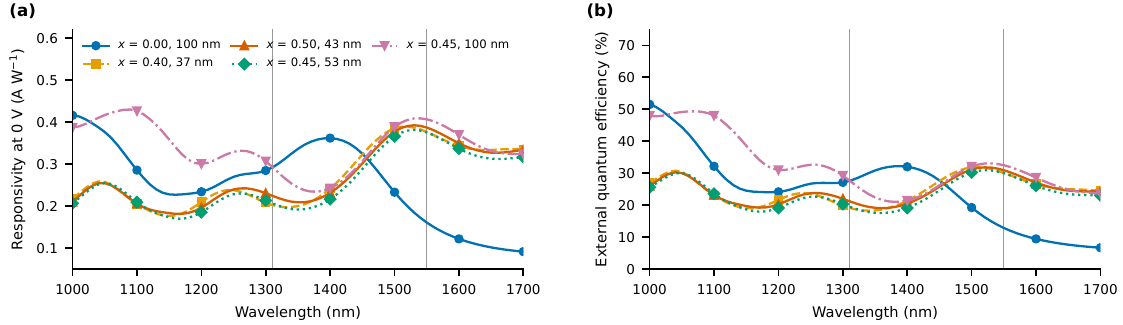}
\caption{Zero-bias drift--diffusion response of the five simulated pixels: (a) responsivity and (b) external quantum efficiency. Vertical lines mark 1310 and 1550\,nm.}
\label{fig:spectra}
\end{figure}

With transport included (Fig.~\ref{fig:spectra}) the \tlbis{} pixel peaks near 1400\,nm and the selenium-rich pixels near 1520\,nm. The primary pair has responsivities of 0.291 and 0.161\,A\,W$^{-1}$ (pixel A) and 0.224 and 0.387\,A\,W$^{-1}$ (pixel B) at 1310 and 1550\,nm, external quantum efficiencies of 28 and 31\,\% at the preferred lines, and $\kappa_2=3.79$ (Table~\ref{tab:merit}). Collection is within 1\,\% of the optical limit. Placing the absorber between two 20\,nm ITO contacts costs 1.5--1.7\,\% parasitic absorption at 1550\,nm and leaves $\kappa_2$ at 3.99 after re-optimising the thickness (Table~S11).

\begin{table*}[!htbp]
\centering
\caption{Response matrices and figures of merit at 300\,K.}
\label{tab:merit}
\scriptsize
\setlength{\tabcolsep}{2.5pt}
\begin{tabular}{>{\raggedright\arraybackslash}p{0.25\linewidth}lll}
\toprule
Quantity & Primary & Comparison & Control \\
\midrule
Compositions $x_A$ / $x_B$ & 0.00 / 0.50 & 0.00 / 0.40 & 0.45 / 0.45 \\
Thicknesses $d_A$ / $d_B$ (nm) & 100 / 43 & 100 / 37 & 53 / 100 \\
Pixel A: $R_{1310}$ / $R_{1550}$ (A\,W$^{-1}$) & 0.2910 / 0.1605 & 0.2910 / 0.1605 & 0.2063 / 0.3748 \\
Pixel B: $R_{1310}$ / $R_{1550}$ (A\,W$^{-1}$) & 0.2243 / 0.3865 & 0.2023 / 0.3759 & 0.2926 / 0.4056 \\
Condition number $\kappa_2$ & 3.79 & 3.52 & 16.61 \\
RMSE at 1310 / 1550\,nm (nW) & 5.45 / 4.78 & 5.29 / 4.59 & 21.15 / 13.71 \\
p95 error (\%), median [95\,\% CI] & 2.13 [2.05, 2.22] & 2.05 [1.98, 2.14] & 7.47 [7.17, 7.86] \\
$D^*_{\rm J}$, A at 1310 / B at 1550\,nm (Jones) & $3.1\times10^{8}$ / $7.1\times10^{8}$ & $3.1\times10^{8}$ / $6.5\times10^{8}$ & $3.4\times10^{8}$ / $5.1\times10^{8}$ \\
$|J_{\rm dark}|$, A / B (A\,cm$^{-2}$) & 1.06 / 0.37 & 1.06 / 0.41 & 0.48 / 0.85 \\
Bandwidth for p95 = 1\,\% (kHz): Johnson / JFET readout & 3.15 / 0.89 & 3.35 / 0.96 & 0.36 / 0.14 \\
\bottomrule
\end{tabular}
\par\smallskip
\begin{minipage}{0.97\linewidth}\scriptsize Responsivities at 0\,V. RMSE and p95 over 5,000 mixtures of 0.25--2\,$\mu$W with 1\,nA rms noise per pixel; the interval covers 200 independent noise draws. Bandwidths with the Johnson noise alone and with the full JFET-input transimpedance chain of Table~S9. Control: best same-composition pair.\end{minipage}
\end{table*}

\subsection{Leakage, gaps and doping}
\label{sec:leakage}

\begin{figure}[!htbp]
\centering
\includegraphics[width=\textwidth]{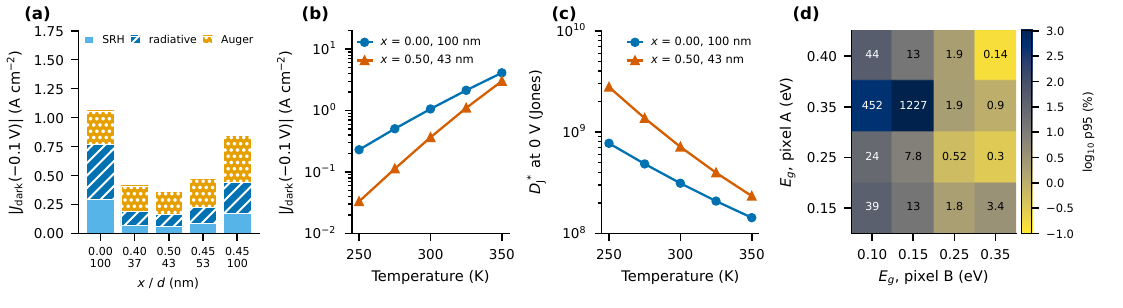}
\caption{(a) Leakage at $-0.1$\,V split into SRH, radiative and Auger parts. (b) Leakage and (c) Johnson-limited detectivity of the primary pixels from 250 to 350\,K. (d) p95 error at 10\,kHz with gap-consistent optics and electronics, for the gaps of pixel A ($x=0$) and pixel B ($x=0.50$); the baseline is 0.15/0.25\,eV.}
\label{fig:leakage}
\end{figure}

\begin{figure}[!htbp]
\centering
\includegraphics[width=\textwidth]{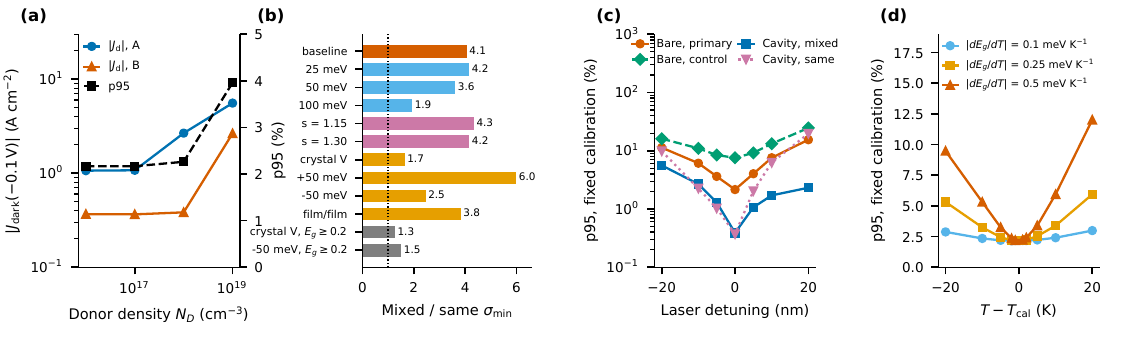}
\caption{Physical realism. (a) Leakage and p95 of the primary pair versus net donor density. (b) Mixed over same-composition $\sigma_{\min}$ for optical scenarios: baseline, disorder broadening, energy stretch $s$, alternative anchors and anchors restricted to gaps $\geq$0.2\,eV. (c) p95 with a fixed calibration under laser detuning for bare and cavity designs. (d) p95 with a fixed calibration versus temperature offset for three values of $|dE_g/dT|$.}
\label{fig:realism}
\end{figure}

At 300\,K the narrow gaps produce 1.06\,A\,cm$^{-2}$ of leakage at $-0.1$\,V in the \tlbis{} pixel and 0.37\,A\,cm$^{-2}$ in the $x=0.50$ pixel (Fig.~\ref{fig:leakage}(a)). Radiative recombination dominates the first (45\,\%, with SRH 28\,\% and Auger 27\,\%) and Auger the second (55\,\%). The Johnson-limited detectivities are $3.1\times10^{8}$ and $7.1\times10^{8}$\,Jones; cooling to 250\,K raises the latter to $2.8\times10^{9}$\,Jones (Fig.~\ref{fig:leakage}(b,c)).

The gap is the main lever, but optics and electronics must move together, because the scissor that sets the gap also moves the absorption band. Fig.~\ref{fig:leakage}(d) and Table~S7 show the coupled result. Raising both gaps, to 0.25\,eV for \tlbis{} and 0.35\,eV for $x=0.50$, keeps the band order and $\kappa_2=3.87$, lifts the detectivities to $2.2\times10^{9}$ and $3.5\times10^{9}$\,Jones, and lowers the p95 error at 10\,kHz from 1.78 to 0.30\,\%; 0.40/0.35\,eV gives 0.14\,\%. Raising the gap of pixel A alone pushes its band below 1310\,nm and degrades the contrast ($\kappa_2=16.7$ for 0.35/0.25\,eV), and some combinations make the two spectral ratios nearly equal ($\kappa_2=663$ for 0.35/0.15\,eV). Wider gaps help only when both films are raised together so that the two ratios stay apart.

Doping sets a second condition (Fig.~\ref{fig:realism}(a), Table~S6). Up to $N_D=10^{17}$\,cm$^{-3}$ nothing changes. At $10^{18}$\,cm$^{-3}$ the leakage of pixel A rises 2.5 times; at the as-grown level of $10^{19}$\,cm$^{-3}$ Auger recombination carries 97\,\% of the leakage, collection falls by 30--40\,\% and the p95 error rises to 3.96\,\% with $\kappa_2=4.73$. Free-carrier absorption is negligible at all these densities ($\kappa_2$ changes by less than 1\,\%). Degenerate films still discriminate, but compensated films with net doping below $10^{17}$\,cm$^{-3}$ are needed to retain the detectivity. The remaining assumptions (Auger coefficient, traps, barriers, mobility) change the responsivity by less than 0.3\,\% (Table~\ref{tab:assumptions}).

\subsection{Power recovery and readout}
\label{sec:recov}

\begin{figure}[!htbp]
\centering
\includegraphics[width=\textwidth]{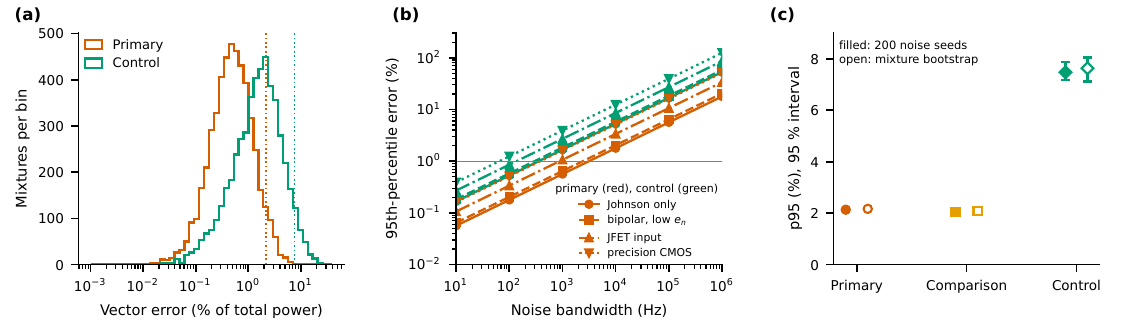}
\caption{(a) Distribution of the vector error for 5,000 mixtures with 1\,nA rms noise; dotted lines mark the 95th percentiles. (b) p95 versus noise bandwidth for the Johnson noise alone and for three transimpedance amplifier classes (Table~S9). (c) p95 with 95\,\% intervals from 200 noise draws (filled) and from a bootstrap over mixtures (open).}
\label{fig:recovery}
\end{figure}

The calibrated primary pair recovers both line powers with RMSE of 5.5 and 4.8\,nW and a p95 error of 2.13\,\% [2.05, 2.22] (Fig.~\ref{fig:recovery}(a,c)). The same mixtures give 2.05\,\% [1.98, 2.14] for the comparison pair and 7.47\,\% [7.17, 7.86] for the control; the difference between control and primary is 5.34 [5.13, 5.64] percentage points. Because the pixels have low resistance, the amplifier's voltage noise is amplified by the noise gain $1/R_0$ and the pixel capacitance adds noise at high frequency. With a low-noise bipolar input stage (1\,nV\,Hz$^{-1/2}$) the primary pair keeps p95 below 1\,\% up to 2.4\,kHz, close to the Johnson limit of 3.2\,kHz. A JFET input stage (3\,nV\,Hz$^{-1/2}$) reduces this to 0.9\,kHz, and a precision CMOS stage (5\,nV\,Hz$^{-1/2}$) to 0.4\,kHz (Fig.~\ref{fig:recovery}(b)). The control reaches 1\,\% only up to 65--360\,Hz with the same amplifiers, so composition coding buys six to nine times the bandwidth at equal accuracy.

\subsection{Fabrication, angle and crosstalk}
\label{sec:robust}

\begin{figure}[!htbp]
\centering
\includegraphics[width=\textwidth]{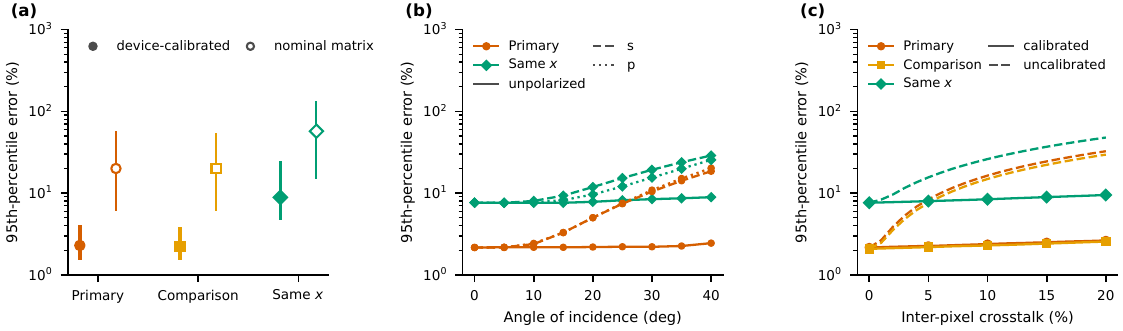}
\caption{(a) 2,000 Monte Carlo devices: median and 5--95\,\% range of p95 with device-level calibration (filled) and with the nominal design matrix (open). (b) Oblique incidence with the normal-incidence calibration. (c) Symmetric crosstalk with and without recalibration.}
\label{fig:robust}
\end{figure}

\begin{table}[!htbp]
\centering
\caption{Fabrication tolerance of the response matrix.}
\label{tab:tolerance}
\footnotesize
\setlength{\tabcolsep}{3pt}
\begin{tabular}{llllll}
\toprule
Design & $\Delta d/d$ (\%) & $\Delta x$ & $\kappa_2$ & p95 recal.\ (\%) & p95 nom.\ (\%) \\
\midrule
Primary & $\pm$0.0 & $\pm$0.00 & 3.79 & 2.17 & 2.2 \\
Primary & $\pm$0.0 & $\pm$0.01 & 4.05 & 2.29 & 5.8 \\
Primary & $\pm$0.0 & $\pm$0.02 & 4.34 & 2.43 & 11.1 \\
Primary & $\pm$2.5 & $\pm$0.00 & 3.83 & 2.21 & 6.4 \\
Primary & $\pm$5.0 & $\pm$0.00 & 3.88 & 2.24 & 12.1 \\
Primary & $\pm$5.0 & $\pm$0.02 & 4.43 & 2.51 & 20.2 \\
Control & $\pm$0.0 & $\pm$0.00 & 16.61 & 7.63 & 7.6 \\
Control & $\pm$0.0 & $\pm$0.01 & 18.19 & 8.37 & 15.9 \\
Control & $\pm$0.0 & $\pm$0.02 & 20.20 & 9.35 & 28.3 \\
Control & $\pm$2.5 & $\pm$0.00 & 18.62 & 8.63 & 27.7 \\
Control & $\pm$5.0 & $\pm$0.00 & 21.15 & 9.95 & 53.3 \\
Control & $\pm$5.0 & $\pm$0.02 & 26.98 & 12.83 & 74.5 \\
\bottomrule
\end{tabular}
\par\smallskip
\begin{minipage}{0.97\linewidth}\scriptsize Worst case over all sign combinations for both pixels. Recal.: matrix measured on the fabricated device; nom.: design matrix. Control: best same-composition pair. Nominal-matrix tolerance for p95 $\le$ 5\,\%: $\pm$1.75\,\% thickness or $\pm$0.0075 in $x$ (primary). Monte Carlo (2,000 devices): median $\kappa_2$ = 3.96 and 95th-percentile p95 = 3.88\,\% for the calibrated primary pair, versus 18.9 and 23.5\,\% for the control.\end{minipage}
\end{table}

Calibration is part of the concept and costs four numbers. With device-level calibration the 2,000 Monte Carlo devices give a median $\kappa_2$ of 3.96 and a 95th percentile of p95 of 3.88\,\%, against 23.5\,\% for the control (Fig.~\ref{fig:robust}(a)). With the nominal design matrix the median p95 rises to 20\,\%. Recalibrated, the primary pair stays below 2.6\,\% for thickness errors of $\pm$5\,\% combined with composition errors of $\pm$0.02 (Table~\ref{tab:tolerance}). Unpolarised light at 40$^\circ$ gives 2.45\,\% with the normal-incidence calibration; polarised light beyond 20$^\circ$ needs calibration at the working angle (Fig.~\ref{fig:robust}(b)). Symmetric crosstalk is absorbed by calibration (2.64\,\% at 20\,\%; Fig.~\ref{fig:robust}(c)). Electrical crosstalk falls to $10^{-3}$ for gaps of 17.6\,$\mu$m at the baseline mobility and 134\,$\mu$m at the bulk-crystal mobility.

\subsection{Temperature, source drift and cavities}
\label{sec:drift}

With the optical constants held fixed, the matrix barely changes between 250 and 350\,K (Table~S4). With the optical gap allowed to shift, one calibration holds for a limited window (Fig.~\ref{fig:realism}(d)). At $|dE_g/dT|=0.5$\,meV\,K$^{-1}$ the p95 error stays below 3.4\,\% within $\pm$5\,K and reaches 5.3--5.9\,\% at $\pm$10\,K; at 0.1\,meV\,K$^{-1}$ a $\pm$20\,K window costs less than 3\,\%. Recalibration restores 1.8--3.4\,\% across 250--350\,K. A practical monitor therefore needs a thermal stabilisation of a few kelvin or a matrix indexed by a temperature sensor.

The steep band edges that create the contrast also make the bare-film pair sensitive to the source wavelength (Fig.~\ref{fig:realism}(c), Table~S8). With the matrix calibrated at the nominal lines, a detuning of $\pm$5\,nm costs 3.6--4.0\,\% and $\pm$10\,nm 6.1--7.6\,\%. Calibrating with the actual sources removes this term; for sources that drift, the drift budget belongs in the design.

Cavities change the picture. With a silica spacer over an ideal mirror, a mixed pair sharing one spacer reaches $\sigma_{\min}=0.921$\,A\,W$^{-1}$ and $\kappa_2=1.32$. One composition with two thicknesses on the same spacer reaches 0.908\,A\,W$^{-1}$, essentially the same (Table~S8). In the cavity regime interference supplies the contrast, as Eq.~(\ref{eq:split}) predicts, and composition is no longer needed for discrimination. It still helps with drift: at $\pm$20\,nm detuning the mixed cavity keeps 2.3--5.6\,\%, against 9.8--19.7\,\% for one composition. The cavity route is preferable wherever a mirror and a spacer controlled to about $\pm$10\,nm (which keeps 91\,\% of $\sigma_{\min}$) can be added. The bare-film route is the one that needs neither.

\subsection{Beyond two lines}
\label{sec:nline}

A 1490\,nm line, common in access networks, appears as 0.50 and 0.65 units of apparent power in the 1310 and 1550\,nm channels per unit input (Table~S5). A third composition resolves it: the best triplet for 1310, 1490 and 1550\,nm ($x=0$/0.35/0.55 at 10/65/15\,nm) has $\kappa_2=12.9$ and p95 of 6.2\,\%, against 33.6 and 14.2\,\% for one composition. Enforcing non-negative powers lowers the primary p95 error from 2.17 to 2.15\,\%.

\section{Discussion}
\label{sec:discussion}

\begin{table*}[!htbp]
\centering
\caption{Design rules for composition-coded two-line detection derived in this work.}
\label{tab:rules}
\footnotesize
\setlength{\tabcolsep}{3pt}
\begin{tabular}{>{\raggedright\arraybackslash}p{0.15\linewidth}>{\raggedright\arraybackslash}p{0.19\linewidth}>{\raggedright\arraybackslash}p{0.38\linewidth}>{\raggedright\arraybackslash}p{0.18\linewidth}}
\toprule
Item & Controlling quantity & Evidence (this work) & Rule \\
\midrule
Contrast & $|\Delta| = |\ln\rho_A-\ln\rho_B|$ & $\kappa_2 \geq \coth(|\Delta|/4)$ & $|\Delta|\geq1$ for $\kappa_2\leq4$ \\
Film thickness & budget per pixel & mixed/same $\sigma_{\min}$: 4.1$\times$ ($\leq$100\,nm), 1.6$\times$ ($\leq$1\,$\mu$m) & $\leq$100\,nm \\
Optical constants & measured $n,k$ of two films & worst-case $\sigma_{\min}$ over 15 scenarios 0.025 A\,W$^{-1}$ & measure before choosing $x$ \\
Net doping & $N_D-N_A$ & p95 2.17\,\% ($\leq10^{17}$) vs 3.96\,\% ($10^{19}$) & $\leq10^{17}$\,cm$^{-3}$ \\
Band gaps & $E_g$ of both films & p95 at 10\,kHz 1.78\,\% (0.15/0.25\,eV) vs 0.30\,\% (0.25/0.35\,eV) & raise both, keep band order \\
Temperature & $|T-T_{\rm cal}|$ & p95 $\leq$3.4\,\% within $\pm$5\,K ($|dE_g/dT|$=0.5\,meV\,K$^{-1}$) & $\pm$5\,K or $T$-indexed $\mathbf{R}$ \\
Source wavelength & laser detuning & p95 $\leq$4.0\,\% within $\pm$5\,nm (bare film) & calibrate with the actual sources \\
Readout & $e_n$, $C_{\rm pd}$ & 1\,\% bandwidth 0.9--3.2\,kHz & $e_n\leq3$\,nV\,Hz$^{-1/2}$ \\
\bottomrule
\end{tabular}
\end{table*}

The bound of Eq.~(\ref{eq:bound}) turns the design question into one number, $|\Delta|$, and Eq.~(\ref{eq:split}) says where it comes from. In films thinner than about 100\,nm, interference gives at most $|\Delta|\approx0.3$, so any pair of one material is limited to $\kappa_2\gtrsim15$. Material dispersion is then the only lever, and the relevant figure of merit of a material system is how far its absorption ratio $\alpha(\lambda_1)/\alpha(\lambda_2)$ can be tuned while the absorption stays strong. \alloy{} combines an extinction coefficient near unity with a band that moves by about 140\,nm across the composition range, which is why it outperforms Ge and InGaAs at thicknesses up to 1\,$\mu$m (Table~\ref{tab:benchmark}). The same analysis explains why the commercial quaternary/InGaAs pair remains superior when epitaxy and micrometre-thick absorbers are available, and why a cavity makes composition unnecessary for discrimination.

Table~\ref{tab:rules} collects the conditions under which a thin-film pair is worth building. The response matrix is robust to fabrication spread, contacts, disorder, doping and readout once calibrated, but it is not robust to the absolute position of the interband bands. The compositions should therefore be chosen after the optical constants of deposited films have been measured; Section~S15 describes how measured $n,k$ replace the computed ones in a single input file. The noise floor is set by the narrow gaps. Films with wider gaps, such as evaporated \tlbise{}~\cite{Mitsas1992,Mitsas1993}, would raise the detectivity five- to sevenfold (Fig.~\ref{fig:leakage}(d)), provided both compositions are raised together.

The application scale follows. Even in the improved case a signal-to-noise ratio of 100 in 1\,kHz needs of the order of 10\,nW per pixel, against 13\,pW for an InGaAs PIN diode~\cite{Hamamatsu}, so the concept addresses line monitoring at microwatt levels: fibre taps, line-power supervision and two-colour sensing with laser sources. The architectural gain is the absence of spectral elements and alignment and a four-number calibration, in films thin enough to be deposited on a readout circuit or a photonic chip. Film growth of the parent compounds by molecular-beam epitaxy and other deposition routes is established for the related tetradymite topological insulators~\cite{Ginley2016}, and the Tl:Bi ratio has been used to tune the carrier density of \tlbise{}~\cite{Eguchi2014}.

Thallium compounds are highly toxic~\cite{ATSDRTl}. A device would require encapsulation of the absorber, for example under the ITO contacts and a dielectric cap, and handling under the controls that apply to Tl-containing semiconductor processing. The amount of material is small: two 100\,nm films on 100\,$\mu$m pixels contain of the order of 10\,ng of thallium.

\section{Conclusions}
\label{sec:conclusions}

For two pixels and two lines, the condition number of the response matrix is bounded by $\coth(|\Delta|/4)$, where $\Delta$ is the difference of the pixels' log responsivity ratios. In bare films thinner than about 100\,nm, interference gives $|\Delta|\lesssim0.3$, and only material dispersion can make the inversion well conditioned. \alloy{} provides it through an interband band that shifts from 1407 to about 1548\,nm with selenium content. A 100\,nm \tlbis{} / 43\,nm $x=0.50$ pair reaches $\kappa_2=3.79$ and recovers both line powers to 2.13\,\% (95th percentile), and the material outperforms Ge/InGaAs up to a 1\,$\mu$m thickness budget. A cavity makes composition unnecessary for discrimination but not for spectral robustness. A realistic device requires measured optical constants before the compositions are fixed, compensated films below $10^{17}$\,cm$^{-3}$, wider gaps in both films, thermal stabilisation within a few kelvin, a low-noise readout and calibration with the actual sources. Under these conditions the model predicts $2$--$4\times10^{9}$\,Jones and 0.3\,\% error at 10\,kHz. The open pipeline is ready to take measured film data.

\section*{CRediT authorship contribution statement}
\textbf{Mohammad Hossein Amirkhani:} Conceptualization, Methodology, Software, Formal analysis, Investigation, Data curation, Visualization, Writing -- original draft. \textbf{Zahra Raeisdanaei:} Validation, Investigation, Formal analysis, Writing -- review \& editing. \textbf{Amirhossein Ahmadkhan Kordbacheh:} Conceptualization, Supervision, Project administration, Writing -- review \& editing.

\section*{Declaration of competing interest}
The authors declare that they have no known competing financial interests or personal relationships that could have appeared to influence the work reported in this paper.

\section*{Funding}
This research received no specific grant from any funding agency in the public, commercial, or not-for-profit sectors.

\section*{Data availability}
All data, code and figures supporting this article are openly available on Zenodo at \href{https://doi.org/\PaperBDOI}{https://doi.org/\PaperBDOI}~\cite{Deposit}, released under CC-BY-4.0 (data) and MIT (code). The deposit includes the first-principles and device inputs with their provenance, the literature optical constants used for the benchmarks, the scripts and logs of all new simulations, and a script that regenerates every derived number, table and figure.

\section*{Declaration of generative AI and AI-assisted technologies in the manuscript preparation process}
During the preparation of this work, the authors used Claude (Anthropic) in order to write and run analysis and simulation scripts, prepare figures and tables, and draft and edit the text. After using this tool/service, the authors reviewed and edited the content as needed and take full responsibility for the content of the published article.

\section*{Appendix A. Supplementary material}
The supplementary material (Sections S1--S15, Figs.~S1--S3 and Tables~S1--S11) is appended to this e-print.

\renewcommand{\bibfont}{\raggedright}
\bibliographystyle{elsarticle-num}
\bibliography{references}

\begin{thebibliography}{10}
\expandafter\ifx\csname url\endcsname\relax
  \def\url#1{\texttt{#1}}\fi
\expandafter\ifx\csname urlprefix\endcsname\relax\def\urlprefix{URL }\fi
\expandafter\ifx\csname href\endcsname\relax
  \def\href#1#2{#2} \def\path#1{#1}\fi

\bibitem{WDMpd}
{Laser Focus World}, Photodiode for {WDM} ({1A391} {PIN} photodiode, 0.8 {A/W}
  at 1300 nm, 0.001 {A/W} at 1550 nm),
  \url{https://www.laserfocusworld.com/detectors-imaging/article/16553480/photodiode-for-wdm},
  accessed 20 November 2026 (n.d.).

\bibitem{Feruglio2008}
S.~Feruglio, G.-N. Lu, P.~Garda, G.~Vasilescu, A review of the {CMOS} buried
  double junction ({BDJ}) photodetector and its applications, Sensors 8 (2008)
  6566--6594.
\newblock \href {https://doi.org/10.3390/s8106566}
  {\path{doi:10.3390/s8106566}}.

\bibitem{ECOS}
M.~Tian, B.~Liu, Z.~Lu, et~al., Miniaturized on-chip spectrometer enabled by
  electrochromic modulation, Light Sci. Appl. 13 (2024) 278.
\newblock \href {https://doi.org/10.1038/s41377-024-01638-4}
  {\path{doi:10.1038/s41377-024-01638-4}}.

\bibitem{Wang2024}
J.~Wang, B.~Pan, Z.~Wang, et~al., Single-pixel p-graded-n junction
  spectrometers, Nat. Commun. 15 (2024) 1773.
\newblock \href {https://doi.org/10.1038/s41467-024-46066-5}
  {\path{doi:10.1038/s41467-024-46066-5}}.

\bibitem{Tunnel2024}
M.~G. Uddin, S.~Das, A.~M. Shafi, et~al., Broadband miniaturized spectrometers
  with a van der {W}aals tunnel diode, Nat. Commun. 15 (2024) 571.
\newblock \href {https://doi.org/10.1038/s41467-024-44702-8}
  {\path{doi:10.1038/s41467-024-44702-8}}.

\bibitem{Niu2025}
Y.~Niu, A.~W. Poon, Broadband sub-bandgap linear photodetection in
  {Ge}$^+$-implanted silicon waveguide photodiode monitors, Adv. Photonics 7
  (2025) 066005.
\newblock \href {https://doi.org/10.1117/1.AP.7.6.066005}
  {\path{doi:10.1117/1.AP.7.6.066005}}.

\bibitem{UnluStrite}
M.~S. {\"U}nl{\"u}, S.~Strite, Resonant cavity enhanced photonic devices, J.
  Appl. Phys. 78 (1995) 607--639.
\newblock \href {https://doi.org/10.1063/1.360322}
  {\path{doi:10.1063/1.360322}}.

\bibitem{Kishino1991}
K.~Kishino, M.~S. {\"U}nl{\"u}, J.-I. Chyi, J.~Reed, L.~Arsenault,
  H.~Morko{\c{c}}, Resonant cavity-enhanced ({RCE}) photodetectors, IEEE J.
  Quantum Electron. 27 (1991) 2025--2034.
\newblock \href {https://doi.org/10.1109/3.83412} {\path{doi:10.1109/3.83412}}.

\bibitem{Xu2011}
S.-Y. Xu, Y.~Xia, L.~A. Wray, et~al., Topological phase transition and texture
  inversion in a tunable topological insulator, Science 332 (2011) 560--564.
\newblock \href {https://doi.org/10.1126/science.1201607}
  {\path{doi:10.1126/science.1201607}}.

\bibitem{Sato2011}
T.~Sato, K.~Segawa, K.~Kosaka, et~al., Unexpected mass acquisition of {D}irac
  fermions at the quantum phase transition of a topological insulator, Nat.
  Phys. 7 (2011) 840--844.
\newblock \href {https://doi.org/10.1038/nphys2058}
  {\path{doi:10.1038/nphys2058}}.

\bibitem{Souma2012}
S.~Souma, K.~Kosaka, T.~Sato, et~al., Spin polarization of gapped {D}irac
  surface states near the topological phase transition in
  {TlBi(S$_{1-x}$Se$_x$)$_2$}, Phys. Rev. Lett. 109 (2012) 186804.
\newblock \href {https://doi.org/10.1103/PhysRevLett.109.186804}
  {\path{doi:10.1103/PhysRevLett.109.186804}}.

\bibitem{Deposit}
M.~H. Amirkhani, Z.~Raeisdanaei, A.~H. Ahmadkhan~Kordbacheh, Data and code for:
  Composition-coded two-line detection at 1310 and 1550 nm: design theory,
  benchmarks and the conditions for a thin-film {TlBi(S$_{1-x}$Se$_x$)$_2$}
  pixel pair, Zenodo, version 3.0.0,
  \href{https://doi.org/\PaperBDOI}{doi:\PaperBDOI} (2026).

\bibitem{Giannozzi2009}
P.~Giannozzi, S.~Baroni, N.~Bonini, et~al., {QUANTUM ESPRESSO}: a modular and
  open-source software project for quantum simulations of materials, J. Phys.:
  Condens. Matter 21 (2009) 395502.
\newblock \href {https://doi.org/10.1088/0953-8984/21/39/395502}
  {\path{doi:10.1088/0953-8984/21/39/395502}}.

\bibitem{Estrella2002}
V.~Estrella, M.~T.~S. Nair, P.~K. Nair, Thallium antimony sulfide and thallium
  bismuth sulfide thin films produced by heating chemically deposited
  multi-layers, Semicond. Sci. Technol. 17 (2002) 1198.
\newblock \href {https://doi.org/10.1088/0268-1242/17/11/312}
  {\path{doi:10.1088/0268-1242/17/11/312}}.

\bibitem{Sato2010}
T.~Sato, K.~Segawa, H.~Guo, K.~Sugawara, S.~Souma, T.~Takahashi, Y.~Ando,
  Direct evidence for the {D}irac-cone topological surface states in the
  ternary chalcogenide {TlBiSe$_2$}, Phys. Rev. Lett. 105 (2010) 136802.
\newblock \href {https://doi.org/10.1103/PhysRevLett.105.136802}
  {\path{doi:10.1103/PhysRevLett.105.136802}}.

\bibitem{Kuroda2010}
K.~Kuroda, M.~Ye, A.~Kimura, et~al., Experimental realization of a
  three-dimensional topological insulator phase in ternary chalcogenide
  {TlBiSe$_2$}, Phys. Rev. Lett. 105 (2010) 146801.
\newblock \href {https://doi.org/10.1103/PhysRevLett.105.146801}
  {\path{doi:10.1103/PhysRevLett.105.146801}}.

\bibitem{LeMardele2023}
F.~Le~Mardel{\'e}, J.~Wyzula, I.~Mohelsky, et~al., Evidence for
  three-dimensional {D}irac conical bands in {TlBiSSe} by optical and
  magneto-optical spectroscopy, Phys. Rev. B 107 (2023) L241101.
\newblock \href {https://doi.org/10.1103/PhysRevB.107.L241101}
  {\path{doi:10.1103/PhysRevB.107.L241101}}.

\bibitem{Mitsas1992}
C.~L. Mitsas, D.~I. Siapkas, Phonon and electronic properties of {TlBiSe$_2$}
  thin films, Solid State Commun. 83 (1992) 857--861.
\newblock \href {https://doi.org/10.1016/0038-1098(92)90900-T}
  {\path{doi:10.1016/0038-1098(92)90900-T}}.

\bibitem{Yeh}
P.~Yeh, Optical Waves in Layered Media, Wiley, New York, 1988.

\bibitem{Malitson}
I.~H. Malitson, Interspecimen comparison of the refractive index of fused
  silica, J. Opt. Soc. Am. 55 (1965) 1205--1209.
\newblock \href {https://doi.org/10.1364/JOSA.55.001205}
  {\path{doi:10.1364/JOSA.55.001205}}.

\bibitem{Byrnes}
S.~J. Byrnes, Multilayer optical calculations, arXiv:1603.02720 (2016).
\newblock \href {https://doi.org/10.48550/arXiv.1603.02720}
  {\path{doi:10.48550/arXiv.1603.02720}}.

\bibitem{Minenkov2024}
A.~Minenkov, S.~Hollweger, J.~Duchoslav, et~al., Monitoring the electrochemical
  failure of indium tin oxide electrodes via operando ellipsometry, ACS Appl.
  Mater. Interfaces 16 (2024) 9517--9531.
\newblock \href {https://doi.org/10.1021/acsami.3c17923}
  {\path{doi:10.1021/acsami.3c17923}}.

\bibitem{Nunley2016}
T.~N. Nunley, N.~S. Fernando, N.~Samarasingha, J.~M. Moya, C.~M. Nelson, A.~A.
  Medina, S.~Zollner, Optical constants of germanium and thermally grown
  germanium dioxide from 0.5 to 6.6 {eV} via a multisample ellipsometry
  investigation, J. Vac. Sci. Technol. B 34 (2016) 061205.
\newblock \href {https://doi.org/10.1116/1.4963075}
  {\path{doi:10.1116/1.4963075}}.

\bibitem{Liu2025Ge}
J.~Liu, Z.~Li, X.~Liu, et~al., Low temperature characteristics of {Ge}-on-{Si}
  waveguide photodetectors: a combined simulation and experimental study,
  Micromachines 16 (2025) 542.
\newblock \href {https://doi.org/10.3390/mi16050542}
  {\path{doi:10.3390/mi16050542}}.

\bibitem{Adachi1989}
S.~Adachi, Optical dispersion relations for {GaP}, {GaAs}, {GaSb}, {InP},
  {InAs}, {InSb}, {Al$_x$Ga$_{1-x}$As}, and {In$_{1-x}$Ga$_x$As$_y$P$_{1-y}$},
  J. Appl. Phys. 66 (1989) 6030--6040.
\newblock \href {https://doi.org/10.1063/1.343580}
  {\path{doi:10.1063/1.343580}}.

\bibitem{Green2008}
M.~A. Green, Self-consistent optical parameters of intrinsic silicon at 300 {K}
  including temperature coefficients, Sol. Energy Mater. Sol. Cells 92 (2008)
  1305--1310.
\newblock \href {https://doi.org/10.1016/j.solmat.2008.06.009}
  {\path{doi:10.1016/j.solmat.2008.06.009}}.

\bibitem{SCAPS}
M.~Burgelman, P.~Nollet, S.~Degrave, Modelling polycrystalline semiconductor
  solar cells, Thin Solid Films 361--362 (2000) 527--532.
\newblock \href {https://doi.org/10.1016/S0040-6090(99)00825-1}
  {\path{doi:10.1016/S0040-6090(99)00825-1}}.

\bibitem{Eguchi2015}
G.~Eguchi, K.~Kuroda, K.~Shirai, Y.~Ando, T.~Shinjo, A.~Kimura, M.~Shiraishi,
  Precise determination of two-carrier transport properties in the topological
  insulator {TlBiSe$_2$}, Phys. Rev. B 91 (2015) 235117.
\newblock \href {https://doi.org/10.1103/PhysRevB.91.235117}
  {\path{doi:10.1103/PhysRevB.91.235117}}.

\bibitem{Eguchi2014}
G.~Eguchi, K.~Kuroda, K.~Shirai, et~al., Surface {S}hubnikov--de {H}aas
  oscillations and nonzero {B}erry phases of the topological hole conduction in
  {Tl$_{1-x}$Bi$_{1+x}$Se$_2$}, Phys. Rev. B 90 (2014) 201307.
\newblock \href {https://doi.org/10.1103/PhysRevB.90.201307}
  {\path{doi:10.1103/PhysRevB.90.201307}}.

\bibitem{Rogalski}
A.~Rogalski, Infrared and Terahertz Detectors, 3rd Edition, CRC Press, Boca
  Raton, 2019.

\bibitem{Graeme1996}
J.~G. Graeme, Photodiode Amplifiers: Op Amp Solutions, McGraw-Hill, New York,
  1996.

\bibitem{Varshni1967}
Y.~P. Varshni, Temperature dependence of the energy gap in semiconductors,
  Physica 34 (1967) 149--154.
\newblock \href {https://doi.org/10.1016/0031-8914(67)90062-6}
  {\path{doi:10.1016/0031-8914(67)90062-6}}.

\bibitem{Hamamatsu}
{Hamamatsu Photonics}, {InGaAs PIN} photodiodes {G12180} series, datasheet
  {KIRD1121E},
  \url{https://www.hamamatsu.com/content/dam/hamamatsu-photonics/sites/documents/99_SALES_LIBRARY/ssd/g12180_series_kird1121e.pdf},
  accessed 19 November 2026 (n.d.).

\bibitem{Mitsas1993}
C.~L. Mitsas, E.~K. Polychroniadis, D.~I. Siapkas, Structural dependence of the
  optical absorption in {TlBiSe$_2$} thin films near the fundamental absorption
  edge, Semicond. Sci. Technol. 8 (1993) S356--S359.
\newblock \href {https://doi.org/10.1088/0268-1242/8/1S/080}
  {\path{doi:10.1088/0268-1242/8/1S/080}}.

\bibitem{Ginley2016}
T.~P. Ginley, Y.~Wang, S.~Law, Topological insulator film growth by molecular
  beam epitaxy: a review, Crystals 6 (2016) 154.
\newblock \href {https://doi.org/10.3390/cryst6110154}
  {\path{doi:10.3390/cryst6110154}}.

\bibitem{ATSDRTl}
{Agency for Toxic Substances and Disease Registry}, Toxic substances portal:
  Thallium,
  \url{https://wwwn.cdc.gov/TSP/Substances/ToxSubstance.aspx?toxid=49},
  accessed 20 November 2026 (n.d.).

\end{thebibliography}


\begin{thebibliography}{10}
\expandafter\ifx\csname url\endcsname\relax
  \def\url#1{\texttt{#1}}\fi
\expandafter\ifx\csname urlprefix\endcsname\relax\def\urlprefix{URL }\fi
\expandafter\ifx\csname href\endcsname\relax
  \def\href#1#2{#2} \def\path#1{#1}\fi

\bibitem{Deposit}
M.~H. Amirkhani, Z.~Raeisdanaei, A.~H. Ahmadkhan~Kordbacheh, Data and code for:
  Composition-coded two-line detection at 1310 and 1550 nm: design theory,
  benchmarks and the conditions for a thin-film {TlBi(S$_{1-x}$Se$_x$)$_2$}
  pixel pair, Zenodo, version 3.0.0,
  \href{https://doi.org/\PaperBDOI}{doi:\PaperBDOI} (2026).

\bibitem{Giannozzi2009}
P.~Giannozzi, S.~Baroni, N.~Bonini, et~al., {QUANTUM ESPRESSO}: a modular and
  open-source software project for quantum simulations of materials, J. Phys.:
  Condens. Matter 21 (2009) 395502.
\newblock \href {https://doi.org/10.1088/0953-8984/21/39/395502}
  {\path{doi:10.1088/0953-8984/21/39/395502}}.

\bibitem{Perdew1996}
J.~P. Perdew, K.~Burke, M.~Ernzerhof, Generalized gradient approximation made
  simple, Phys. Rev. Lett. 77 (1996) 3865--3868.
\newblock \href {https://doi.org/10.1103/PhysRevLett.77.3865}
  {\path{doi:10.1103/PhysRevLett.77.3865}}.

\bibitem{Schlipf2015}
M.~Schlipf, F.~Gygi, Optimization algorithm for the generation of {ONCV}
  pseudopotentials, Comput. Phys. Commun. 196 (2015) 36--44.
\newblock \href {https://doi.org/10.1016/j.cpc.2015.05.011}
  {\path{doi:10.1016/j.cpc.2015.05.011}}.

\bibitem{LeMardele2023}
F.~Le~Mardel{\'e}, J.~Wyzula, I.~Mohelsky, et~al., Evidence for
  three-dimensional {D}irac conical bands in {TlBiSSe} by optical and
  magneto-optical spectroscopy, Phys. Rev. B 107 (2023) L241101.
\newblock \href {https://doi.org/10.1103/PhysRevB.107.L241101}
  {\path{doi:10.1103/PhysRevB.107.L241101}}.

\bibitem{Yeh}
P.~Yeh, Optical Waves in Layered Media, Wiley, New York, 1988.

\bibitem{Estrella2002}
V.~Estrella, M.~T.~S. Nair, P.~K. Nair, Thallium antimony sulfide and thallium
  bismuth sulfide thin films produced by heating chemically deposited
  multi-layers, Semicond. Sci. Technol. 17 (2002) 1198.
\newblock \href {https://doi.org/10.1088/0268-1242/17/11/312}
  {\path{doi:10.1088/0268-1242/17/11/312}}.

\bibitem{Sato2010}
T.~Sato, K.~Segawa, H.~Guo, K.~Sugawara, S.~Souma, T.~Takahashi, Y.~Ando,
  Direct evidence for the {D}irac-cone topological surface states in the
  ternary chalcogenide {TlBiSe$_2$}, Phys. Rev. Lett. 105 (2010) 136802.
\newblock \href {https://doi.org/10.1103/PhysRevLett.105.136802}
  {\path{doi:10.1103/PhysRevLett.105.136802}}.

\bibitem{Xu2011}
S.-Y. Xu, Y.~Xia, L.~A. Wray, et~al., Topological phase transition and texture
  inversion in a tunable topological insulator, Science 332 (2011) 560--564.
\newblock \href {https://doi.org/10.1126/science.1201607}
  {\path{doi:10.1126/science.1201607}}.

\bibitem{Sato2011}
T.~Sato, K.~Segawa, K.~Kosaka, et~al., Unexpected mass acquisition of {D}irac
  fermions at the quantum phase transition of a topological insulator, Nat.
  Phys. 7 (2011) 840--844.
\newblock \href {https://doi.org/10.1038/nphys2058}
  {\path{doi:10.1038/nphys2058}}.

\bibitem{Mitsas1992}
C.~L. Mitsas, D.~I. Siapkas, Phonon and electronic properties of {TlBiSe$_2$}
  thin films, Solid State Commun. 83 (1992) 857--861.
\newblock \href {https://doi.org/10.1016/0038-1098(92)90900-T}
  {\path{doi:10.1016/0038-1098(92)90900-T}}.

\bibitem{SCAPS}
M.~Burgelman, P.~Nollet, S.~Degrave, Modelling polycrystalline semiconductor
  solar cells, Thin Solid Films 361--362 (2000) 527--532.
\newblock \href {https://doi.org/10.1016/S0040-6090(99)00825-1}
  {\path{doi:10.1016/S0040-6090(99)00825-1}}.

\end{thebibliography}

\end{document}


\begin{frontmatter}
\title{Supplementary material for: Composition-coded two-line detection at 1310 and 1550\,nm: design theory, benchmarks and the conditions for a thin-film \texorpdfstring{\alloy{}}{TlBi(S1-xSex)2} pixel pair}
\author{Mohammad Hossein Amirkhani, Zahra Raeisdanaei, Amirhossein Ahmadkhan Kordbacheh}
\begin{abstract}
This supplement documents the first-principles calculations behind the optical constants, their reconstruction and gap anchoring, the additional optical screens, the device-simulation inputs and complete run logs, the temperature series, the leakage--contrast trade-off, the extended recovery analyses, the doping series, the gap-consistent coupling of optics and electronics, the cavity and detuning analysis, the readout chain, the optical scenario tests, the transparent-contact stack and the reproducibility path. Figure, table and equation numbers carry the prefix S; unprefixed numbers refer to the main text.
\end{abstract}
\end{frontmatter}

\section{First-principles calculations}
\label{sec:s-dft}

The dielectric functions come from the companion electronic-structure study of the alloy series~\cite{Deposit}. Calculations used Quantum ESPRESSO 7.4.1~\cite{Giannozzi2009} with the PBE functional~\cite{Perdew1996}, fully relativistic SG15 ONCV norm-conserving pseudopotentials (version 3.3.0)~\cite{Schlipf2015}, plane-wave and charge-density cutoffs of 70 and 280\,Ry, noncollinear spin--orbit coupling and cold smearing of 0.005\,Ry. The cell is the four-atom rhombohedral primitive cell of $R\bar{3}m$. Intermediate compositions use a virtual-crystal chalcogen pseudopotential with Se fraction $x$ on both chalcogen sites; equilibrium geometries were obtained from variable-cell relaxation or fixed-volume scans of $c/a$ and $u$. Self-consistent calculations used unshifted $12\times12\times12$ $k$ meshes. The optical step used a non-self-consistent calculation with 90 bands on a $10\times10\times10$ mesh and \texttt{epsilon.x} in the independent-particle approximation, with Gaussian interband broadening of 0.1\,eV, intraband broadening of 0.05\,eV and 2400 frequency points from 0 to 12\,eV. Local-field and excitonic effects are not included. The virtual-crystal approximation contains no alloy disorder; the additional broadening tests of Section~\ref{sec:s-scen} address this. The equilibrium PBE+SOC band structures are inverted at $\Gamma$ with $\mathbb Z_2=(1;000)$ at all eleven compositions and gaps of 64--201\,meV (\url{data/cross_project/T2_electronic_topology.csv}).

\section{Optical constants from the dielectric function}
\label{sec:s-optics}

Section~S1 describes the first-principles dielectric tensors at eleven compositions. We rebuild the optical constants used in the main text from the raw tensor in three steps.
(i) Intraband weight below the PBE absorption onset $E_g^{\rm PBE}$ is removed, so that only interband transitions remain.
(ii) The interband $\varepsilon_2$ is shifted rigidly to the reference gap,
\begin{equation}
\varepsilon_2^{\rm sc}(E)=\varepsilon_2\!\left(E-\Delta\right),\qquad \Delta=E_g^{\rm ref}(x)-E_g^{\rm PBE}(x),
\end{equation}
which preserves the oscillator strength of each transition.
(iii) The real part follows from the Kramers--Kronig relation, evaluated with Maclaurin's opposite-parity summation on the uniform energy grid,
\begin{equation}
\varepsilon_1(E)=1+\frac{2}{\pi}\,\mathcal P\!\int_0^\infty\frac{E'\varepsilon_2(E')}{E'^2-E^2}\,dE' .
\end{equation}
The complex index is $n-ik=\sqrt{\varepsilon_1-i\varepsilon_2}$. With the baseline anchors this procedure reproduces the archived ordinary-ray constants to $|\Delta n|\leq2.2\times10^{-3}$ and $|\Delta k|\leq8.4\times10^{-4}$, and the archived optical ranking of all 55 pairs to $3\times10^{-16}$\,A\,W$^{-1}$ in $\sigma_{\min}$. The script \url{code/optics_rebuild.py} implements the three steps; \url{code/a01_optics.py} applies them to every anchor set.

The scissor values $\Delta$ for the baseline anchors range from 0.043\,eV ($x=0.45$) to 0.17\,eV ($x=1$) (\url{derived/anchor_sets.json}). Because the main absorption band near 0.8\,eV lies far above the gap, the scissor shifts its position by the same amount, which is why the anchor choice changes the ranking of individual pairs (Fig.~\ref{fig:s-anchor}) but not the composition advantage (Table~\ref{tab:s-anchors}).

\paragraph{Comparison with measured TlBiSSe} Room-temperature reflectance and ellipsometry of TlBiSSe single crystals (Tl:Bi:Se:S close to 1:1:1:1, i.e.\ $x\approx0.53$) give a nearly flat reflectance of about 0.4 between 0.25 and 0.8\,eV, a high-frequency permittivity of 24.6--28.4 and a strong interband peak near 2.5\,eV~\cite{LeMardele2023}. The computed ordinary constants give a mean normal-incidence reflectance of 0.43 (0.39--0.50) at $x=0.50$ and 0.43 (0.38--0.51) at $x=0.55$ over the same range, and $\varepsilon_1=25.6$ and 27.4 at 0.3\,eV. The main PBE $\varepsilon_2$ peak lies at 1.95\,eV, which motivates the energy-stretch scenarios of Section~\ref{sec:s-scen} (\url{derived/experiment_check.json}). The measured crystals are degenerately doped ($2.9$--$5.6\times10^{19}$\,cm$^{-3}$) and nearly gapless (32\,meV); their Drude response lies below 0.12\,eV and does not affect the comparison above 0.25\,eV.

\paragraph{Uniaxial transfer matrix} The alloy is optically uniaxial with the $c$ axis along the film normal. For a plane wave with in-plane wave-vector component $s=\sin\theta$ (incidence from air), the normal wave-vector components and characteristic admittances inside the film are
\begin{equation}
k_z^{\rm TE}=\sqrt{N_o^2-s^2},\quad \eta^{\rm TE}=k_z^{\rm TE};\qquad
k_z^{\rm TM}=\frac{N_o}{N_e}\sqrt{N_e^2-s^2},\quad \eta^{\rm TM}=\frac{N_o^2}{k_z^{\rm TM}},
\end{equation}
with $N_{o,e}=n_{o,e}-ik_{o,e}$ in the $\exp(i\omega t)$ convention of the characteristic matrix~\cite{Yeh}. At $\theta=0$ both polarisations reduce to the isotropic result with $N_o$; the implementation reproduces the isotropic absorptance to $4\times10^{-16}$ (\url{derived/robustness_checks.json}). The extraordinary constants enter only at oblique incidence through the TM wave.

\section{Additional optical screens}
\label{sec:s-screens}

Table~\ref{tab:s-optical} collects the controls of the unity-collection screen. Fixing both thicknesses at 100\,nm (``shared thickness'') isolates the composition lever: the best pair still reaches 3.6 times the best same-composition value. Isotropic constants (the trace of the dielectric tensor) and an extended thickness range leave the leading pairs essentially unchanged. With an ideal back mirror and a lossless spacer optimised on a coarse grid, interference alone becomes strong enough to give same-composition pairs a response matrix as good as mixed ones; Section~\ref{sec:s-cavity} treats cavities in full, including a spacer shared by both pixels and the tolerance to source detuning.

\begin{table}[!htbp]
\centering
\caption{Optical screening controls (unity collection).}
\label{tab:s-optical}
\footnotesize
\setlength{\tabcolsep}{3pt}
\begin{tabular}{>{\raggedright\arraybackslash}p{0.42\linewidth}lll}
\toprule
Screen & $x_A/x_B$ & $d_A/d_B$ (nm) & $\sigma_{\min}$ (A/W) \\
\midrule
Bare film, best mixed pair & 0.00/0.40 & 100/37 & 0.1468 \\
Bare film, primary pair & 0.00/0.50 & 100/43 & 0.1410 \\
Bare film, best same composition & 0.45/0.45 & 53/100 & 0.0361 \\
Shared thickness (composition only) & 0.00/0.35 & 100/100 & 0.1307 \\
Isotropic optical constants & 0.00/0.35 & 100/40 & 0.1235 \\
Thickness range 10--150 nm & 0.00/0.40 & 123/33 & 0.1631 \\
Ideal mirror, mixed (coarse grid) & 0.20/0.65 & 100/30 & 0.9018 \\
Ideal mirror, same composition & 0.35/0.35 & 30/90 & 0.8897 \\
\bottomrule
\end{tabular}
\par\smallskip
\begin{minipage}{0.97\linewidth}\scriptsize $\sigma_{\min}$: worst case over $\pm2$\,nm thickness errors. Mirror screens: ideal back reflector behind a lossless spacer, both optimised on a coarse grid.\end{minipage}
\end{table}

\section{Gap anchors}
\label{sec:s-anchors}

The baseline reference gap is $E_g^{\rm ref}=0.15+0.20x$\,eV. The \tlbis{} end point is the optical gap of chemically deposited \tlbis{} films~\cite{Estrella2002}; the \tlbise{} end point is the bulk gap measured by angle-resolved photoemission~\cite{Sato2010}. The archived dataset attributed the \tlbis{} value to the photoemission study of Ref.~\cite{Xu2011}; the value is in fact the film result of Ref.~\cite{Estrella2002}, and the corrected source list is part of the deposit (\url{data/cross_project/reference_gaps.SOURCES_v2.txt}).

Two observations support the linear form for these optical constants. First, the PBE+SOC band structures from which the dielectric functions derive are inverted at $\Gamma$ with $\mathbb Z_2=(1;000)$ at all eleven compositions and have gaps of 64--201\,meV that vary smoothly with $x$, with no closure (\url{data/cross_project/T2_electronic_topology.csv}). A V-shaped scissor with a zero at $x=0.5$, as observed in single crystals~\cite{Xu2011,Sato2011}, would therefore impose a feature that the underlying spectra do not have. Second, hybrid-functional (HSE06) calculations at two experimental \tlbis{} lattices give $\Gamma$ gaps of 0.24 and 0.28\,eV (\url{data/cross_project/hse.csv}), above the film value. The $+50$\,meV set, which moves \tlbis{} towards these values, raises the composition advantage from 4.07 to 6.0 (Table~\ref{tab:s-anchors}), so the film-anchored baseline is the conservative choice.

\begin{figure}[!htbp]
\centering
\includegraphics[width=0.62\textwidth]{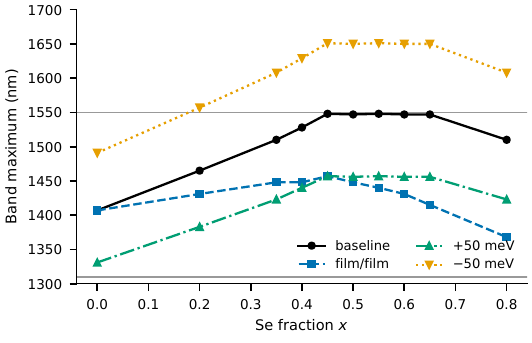}
\caption{Wavelength of the interband absorption maximum versus Se fraction for four of the anchor sets of Table~\ref{tab:s-anchors}; the horizontal line marks 1550\,nm. The crystal V set, whose scissor closes the gap at $x=0.5$, moves the band below 1350\,nm near the closure and is listed in \url{derived/anchor_sets.json}.}
\label{fig:s-anchor}
\end{figure}

Table~\ref{tab:s-anchors} and Fig.~\ref{fig:s-anchor} show the complete screen for five anchor sets: the baseline; film gaps at both ends (0.15\,eV for \tlbis{}~\cite{Estrella2002}, 0.46\,eV for evaporated \tlbise{} films, the centre of the reported 0.45--0.47\,eV~\cite{Mitsas1992}); the baseline shifted by $\pm50$\,meV; and the crystal V shape (0.35\,eV at both ends, closing at $x_c=0.5$~\cite{Sato2011}). In every set the best mixed pair beats the best same-composition pair, by factors from 1.65 to 6.0, and at least 31 of the 55 mixed pairs do so.

\begin{table*}[!htbp]
\centering
\caption{Robustness of the optical screen to the gap anchors of the scissor correction.}
\label{tab:s-anchors}
\footnotesize
\setlength{\tabcolsep}{3pt}
\begin{tabular}{>{\raggedright\arraybackslash}p{0.2\linewidth}>{\raggedright\arraybackslash}p{0.165\linewidth}>{\raggedright\arraybackslash}p{0.11\linewidth}>{\raggedright\arraybackslash}p{0.085\linewidth}>{\raggedright\arraybackslash}p{0.12\linewidth}>{\raggedright\arraybackslash}p{0.1\linewidth}>{\raggedright\arraybackslash}p{0.1\linewidth}}
\toprule
Anchor set & $E_g$ at $x=0/0.5/1$ (eV) & Best pair & $\sigma_{\min}$ (A/W) & Advantage & Mixed $>$ best same & Primary rank \\
\midrule
Film TlBiS$_2$ / ARPES TlBiSe$_2$, linear (baseline) & 0.15/0.25/0.35 & 0.00/0.40 & 0.1468 & 4.07 & 52/55 & 4 \\
Film / film, linear & 0.15/0.30/0.46 & 0.00/0.35 & 0.1254 & 3.83 & 47/55 & 4 \\
Baseline $+50$ meV & 0.20/0.30/0.40 & 0.00/0.45 & 0.1924 & 6.00 & 44/55 & 2 \\
Baseline $-50$ meV & 0.10/0.20/0.30 & 0.20/1.00 & 0.0996 & 2.47 & 43/55 & 50 \\
Crystal, closing at $x_c=0.5$ & 0.35/0.00/0.35 & 0.50/0.80 & 0.0997 & 1.65 & 31/55 & 26 \\
\bottomrule
\end{tabular}
\par\smallskip
\begin{minipage}{0.97\linewidth}\scriptsize Advantage: best mixed over best same-composition $\sigma_{\min}$. Primary rank: rank of the $x=0/0.50$ pair among the 55 mixed pairs.\end{minipage}
\end{table*}

\section{Device simulations}
\label{sec:s-device}

\paragraph{Device definition} Each pixel is a single \alloy{} layer of thickness $d$ between two carrier-selective contacts in SCAPS-1D 3.3.12~\cite{SCAPS}, illuminated through the right contact; the absorption profile is imposed from the transfer-matrix calculation. The contact work functions place the Fermi level 40\,meV from the valence edge at the left contact and from the conduction edge at the right contact. Surface recombination velocities are $10^7$\,cm\,s$^{-1}$ for the collected carrier and 1\,cm\,s$^{-1}$ for the blocked carrier at each contact. Shallow donors $N_D=10^{16}$\,cm$^{-3}$, a single neutral midgap trap ($N_t=10^{15}$\,cm$^{-3}$, $\sigma_n=\sigma_p=10^{-15}$\,cm$^2$), $B=10^{-10}$\,cm$^3$\,s$^{-1}$ and $C_n=C_p=10^{-27}$\,cm$^6$\,s$^{-1}$ complete the baseline. Thermal velocities are $10^7$\,cm\,s$^{-1}$. The definition files of the archived study are reused unchanged; every change is applied in the run scripts (Table~\ref{tab:s-cases}).

\paragraph{Permittivity} The static permittivity obtained from density-functional perturbation theory is strongly anisotropic, with $\varepsilon_{0,xx}$ between 173 and 186 in the layer plane and $\varepsilon_{0,zz}$ between 77 and 79 along $c$ (\url{data/cross_project/dfpt.csv}). In a vertical device the electrostatic potential varies only along $z$, so Poisson's equation contains $\varepsilon_{0,zz}$ alone.

\paragraph{Generation and extraction} The depth-resolved absorption from the transfer-matrix calculation at 1310 and 1550\,nm is written to SCAPS generation files (\url{data/archive/swir_scaps/generation}) and loaded with the \texttt{generationfromfile} action, one electron--hole pair per absorbed photon. Each case runs two illuminated sweeps. The 1310\,nm sweep runs from $-0.1$\,V to $+0.1$\,mV in 0.1\,mV steps and yields $R_{1310}=J(0)/P$, the recombination components at $-0.1$\,V and the symmetric slope at 0\,V. The 1550\,nm sweep spans 0 to $+0.1$\,mV and yields $R_{1550}$. The leakage is $J(-0.1\,{\rm V})+J_{\rm ph}$; $r_0$ is the inverse symmetric slope, corrected by each pixel's ratio of symmetric to one-sided slope where only the one-sided slope is available. Values are read from the native SCAPS output tables (\url{data/new_scaps/extracted.csv}) and processed by \url{code/a02_electrical.py}.

\paragraph{Validation} With Auger recombination switched off, the new chain reproduces the archived simulations to $\leq4\times10^{-8}$\,A\,W$^{-1}$ in responsivity, $\leq3\times10^{-8}$\,A\,cm$^{-2}$ in leakage and 0.3\,\% in $r_0$ (\url{derived/electrical_v2.json}).

\begin{figure}[!htbp]
\centering
\includegraphics[width=0.62\textwidth]{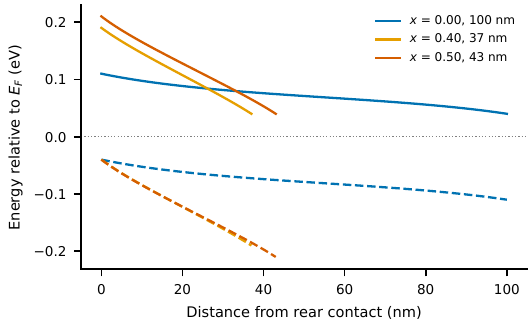}
\caption{Equilibrium conduction-band (solid) and valence-band (dashed) edges relative to the Fermi level at 300\,K for the \tlbis{} (100\,nm), $x=0.40$ (37\,nm) and $x=0.50$ (43\,nm) pixels. The valence edges of the two Se-containing pixels nearly coincide.}
\label{fig:s-bands}
\end{figure}

\paragraph{Equilibrium bands} Figure~\ref{fig:s-bands} shows the equilibrium band edges of the three compositions used in the mixed pairs. The intrinsic films carry a weak built-in field set by the selective contacts.

\paragraph{Run log} The 54 simulations of Table~\ref{tab:s-cases} were executed through the SCAPS automation interface in six sessions with identifiers 20261119-174912-31033d (baseline, Auger off and on), 20261119-175142-f96593 (Auger range), 20261119-175408-e8f5de (mobility), 20261119-175555-3a5aef and 20261119-180012-2858bd (temperature), and 20261119-180400-ac1550 (gap, barrier and trap series). The scripts are in \url{data/new_scaps/scripts}, generated by \url{code/make_scaps_cases.py}. Short pilot sessions used to validate the script syntax are not part of any result. Table~\ref{tab:s-cases} lists every case with its result.

{\scriptsize
\setlength{\tabcolsep}{3pt}
\begin{longtable}{l>{\raggedright\arraybackslash}p{0.36\linewidth}llll}
\caption{Log of the new SCAPS-1D 3.3.12 simulations (this work).}\label{tab:s-cases}\\
\toprule
Case & Changes from baseline & $R_{1310}$ & $R_{1550}$ & $|J_d|$ & $r_0$ \\
\midrule
\endfirsthead
\toprule
Case & Changes from baseline & $R_{1310}$ & $R_{1550}$ & $|J_d|$ & $r_0$ \\
\midrule
\endhead
\bottomrule
\endlastfoot
aug0\_x000\_100nm & $C=0$ & 0.2913 & 0.1607 & 0.7764 & 0.03769 \\
aug0\_x050\_43nm & $C=0$ & 0.2244 & 0.3866 & 0.1659 & 0.181 \\
base\_x000\_100nm & baseline & 0.2910 & 0.1605 & 1.063 & 0.01914 \\
base\_x040\_37nm & baseline & 0.2023 & 0.3759 & 0.411 & 0.04894 \\
base\_x050\_43nm & baseline & 0.2243 & 0.3865 & 0.3664 & 0.05669 \\
base\_x045\_53nm & baseline & 0.2063 & 0.3748 & 0.4762 & 0.04378 \\
base\_x045\_100nm & baseline & 0.2926 & 0.4056 & 0.8474 & 0.02571 \\
auglo\_x000\_100nm & $C=10^{-28}$ & 0.2912 & 0.1606 & 0.805 & 0.03435 \\
auglo\_x040\_37nm & $C=10^{-28}$ & 0.2023 & 0.3759 & 0.2162 & 0.1254 \\
auglo\_x050\_43nm & $C=10^{-28}$ & 0.2243 & 0.3866 & 0.1859 & 0.1484 \\
aughi\_x000\_100nm & $C=10^{-26}$ & 0.2882 & 0.1592 & 3.64 & 0.003565 \\
aughi\_x040\_37nm & $C=10^{-26}$ & 0.2019 & 0.3750 & 2.357 & 0.006914 \\
aughi\_x050\_43nm & $C=10^{-26}$ & 0.2237 & 0.3854 & 2.168 & 0.007927 \\
mu\_x000\_100nm & $\mu_n$=1450, $\mu_p$=290 & 0.2916 & 0.1608 & 1.063 & 0.01909 \\
mu\_x040\_37nm & $\mu_n$=1450, $\mu_p$=290 & 0.2024 & 0.3760 & 0.411 & 0.04892 \\
mu\_x050\_43nm & $\mu_n$=1450, $\mu_p$=290 & 0.2244 & 0.3866 & 0.3664 & 0.05666 \\
mu\_x045\_53nm & $\mu_n$=1450, $\mu_p$=290 & 0.2064 & 0.3750 & 0.4764 & 0.04374 \\
mu\_x045\_100nm & $\mu_n$=1450, $\mu_p$=290 & 0.2932 & 0.4065 & 0.848 & 0.02565 \\
T250\_x000\_100nm & $T=250$\,K & 0.2913 & 0.1607 & 0.2304 & 0.09767 \\
T250\_x040\_37nm & $T=250$\,K & 0.2023 & 0.3759 & 0.04199 & 0.5401 \\
T250\_x050\_43nm & $T=250$\,K & 0.2243 & 0.3866 & 0.03314 & 0.7145 \\
T250\_x045\_53nm & $T=250$\,K & 0.2064 & 0.3749 & 0.04709 & 0.5008 \\
T250\_x045\_100nm & $T=250$\,K & 0.2930 & 0.4062 & 0.08834 & 0.2736 \\
T275\_x000\_100nm & $T=275$\,K & 0.2912 & 0.1606 & 0.5059 & 0.04209 \\
T275\_x040\_37nm & $T=275$\,K & 0.2023 & 0.3759 & 0.1347 & 0.1544 \\
T275\_x050\_43nm & $T=275$\,K & 0.2243 & 0.3865 & 0.1128 & 0.1907 \\
T275\_x045\_53nm & $T=275$\,K & 0.2063 & 0.3749 & 0.1534 & 0.1406 \\
T275\_x045\_100nm & $T=275$\,K & 0.2928 & 0.4060 & 0.2812 & 0.0798 \\
T325\_x000\_100nm & $T=325$\,K & 0.2907 & 0.1604 & 2.138 & 0.009211 \\
T325\_x040\_37nm & $T=325$\,K & 0.2022 & 0.3758 & 1.164 & 0.01731 \\
T325\_x050\_43nm & $T=325$\,K & 0.2242 & 0.3864 & 1.101 & 0.01895 \\
T325\_x045\_53nm & $T=325$\,K & 0.2062 & 0.3746 & 1.372 & 0.01522 \\
T325\_x045\_100nm & $T=325$\,K & 0.2922 & 0.4051 & 2.366 & 0.009186 \\
T350\_x000\_100nm & $T=350$\,K & 0.2903 & 0.1602 & 4.124 & 0.004686 \\
T350\_x040\_37nm & $T=350$\,K & 0.2022 & 0.3756 & 3.033 & 0.006784 \\
T350\_x050\_43nm & $T=350$\,K & 0.2241 & 0.3862 & 3.021 & 0.007078 \\
T350\_x045\_53nm & $T=350$\,K & 0.2061 & 0.3744 & 3.629 & 0.005874 \\
T350\_x045\_100nm & $T=350$\,K & 0.2916 & 0.4042 & 6.073 & 0.003613 \\
eg025\_x000\_100nm & $E_g$=0.25, $\phi_L$=3.64, $E_t$=0.125 & 0.2915 & 0.1608 & 0.04521 & 0.7343 \\
eg035\_x000\_100nm & $E_g$=0.35, $\phi_L$=3.74, $E_t$=0.175 & 0.2915 & 0.1608 & 0.00363 & 12.35 \\
eg040\_x000\_100nm & $E_g$=0.4, $\phi_L$=3.79, $E_t$=0.2 & 0.2915 & 0.1608 & 0.001165 & 41.86 \\
eg010\_x050\_43nm & $E_g$=0.1, $\phi_L$=3.51, $E_t$=0.05 & 0.2165 & 0.3727 & 175.6 & 5.174e-05 \\
eg015\_x050\_43nm & $E_g$=0.15, $\phi_L$=3.56, $E_t$=0.075 & 0.2232 & 0.3846 & 20.07 & 0.0006682 \\
eg035\_x050\_43nm & $E_g$=0.35, $\phi_L$=3.76, $E_t$=0.175 & 0.2243 & 0.3866 & 0.01216 & 2.535 \\
bar20\_x045\_53nm & $C=0$, $\phi_L$=3.668, $\phi_R$=3.468 & 0.2064 & 0.3749 & 0.2196 & 0.1353 \\
bar60\_x045\_53nm & $C=0$, $\phi_L$=3.628, $\phi_R$=3.508 & 0.2064 & 0.3749 & 0.2405 & 0.1243 \\
bar20\_x045\_100nm & $C=0$, $\phi_L$=3.668, $\phi_R$=3.468 & 0.2930 & 0.4062 & 0.4247 & 0.06946 \\
bar60\_x045\_100nm & $C=0$, $\phi_L$=3.628, $\phi_R$=3.508 & 0.2930 & 0.4062 & 0.4582 & 0.06494 \\
nt14\_x000\_100nm & $N_t$=1e+14 & 0.2910 & 0.1605 & 0.7958 & 0.02203 \\
nt14\_x040\_37nm & $N_t$=1e+14 & 0.2023 & 0.3759 & 0.3484 & 0.05279 \\
nt14\_x050\_43nm & $N_t$=1e+14 & 0.2243 & 0.3865 & 0.309 & 0.06137 \\
nt16\_x000\_100nm & $N_t$=1e+16 & 0.2901 & 0.1601 & 3.726 & 0.008313 \\
nt16\_x040\_37nm & $N_t$=1e+16 & 0.2022 & 0.3758 & 1.036 & 0.02832 \\
nt16\_x050\_43nm & $N_t$=1e+16 & 0.2242 & 0.3864 & 0.9395 & 0.03218 \\
\multicolumn{6}{p{0.95\linewidth}}{\scriptsize Baseline: 300\,K, $C=10^{-27}$\,cm$^6$\,s$^{-1}$, inputs of Table~1. Units: $R$ in A/W at 0\,V; $|J_d|$ in A\,cm$^{-2}$ at $-0.1$\,V; $r_0$ in $\Omega$\,cm$^2$; $E_g$, $E_t$ (above $E_V$) and contact work functions $\phi_{L,R}$ in eV; $N_t$ in cm$^{-3}$; $\mu$ in cm$^2$\,V$^{-1}$\,s$^{-1}$. Sessions: 20261119-174912-31033d (aug0, base); 20261119-175142-f96593 (auglo, aughi); 20261119-175408-e8f5de (mu); 20261119-175555-3a5aef (T250, T275); 20261119-180012-2858bd (T325, T350); 20261119-180400-ac1550 (eg025, eg035, eg040, eg010, eg015, bar20, bar60, nt14, nt16).}\\
\end{longtable}
}

\section{Temperature series}
\label{sec:s-temperature}

Table~\ref{tab:s-temperature} lists the figures of merit from 250 to 350\,K. These runs hold the optical constants at their 300\,K values, so they isolate the electrical temperature dependence: the condition number varies only in the fourth significant figure, while leakage and detectivity change strongly. The shift of the optical gap with temperature is treated separately in the main text (Section~4.8, Fig.~7(d)), where it limits a single calibration to about $\pm$5\,K for $|dE_g/dT|=0.5$\,meV\,K$^{-1}$ (\url{derived/temperature_optics.csv}, \url{derived/temperature_tolerance.csv}).

\begin{table*}[!htbp]
\centering
\caption{Temperature dependence (250--350\,K).}
\label{tab:s-temperature}
\footnotesize
\setlength{\tabcolsep}{2.5pt}
\begin{tabular}{ll>{\raggedright\arraybackslash}p{0.07\linewidth}>{\raggedright\arraybackslash}p{0.07\linewidth}>{\raggedright\arraybackslash}p{0.11\linewidth}ll}
\toprule
$T$ (K) & Design & $\kappa_2$ & p95 (\%) & p95, 300\,K cal.\ (\%) & $|J_d|$ A / B (A/cm$^2$) & $D^*_{\rm J}$ A / B (Jones) \\
\midrule
250 & Primary & 3.791 & 2.16 & 2.16 & 0.23 / 0.0331 & $7.7\times10^{8}$ / $2.8\times10^{9}$ \\
250 & Comparison & 3.520 & 2.08 & 2.09 & 0.23 / 0.042 & $7.7\times10^{8}$ / $2.4\times10^{9}$ \\
250 & Control & 16.614 & 7.63 & 7.66 & 0.0471 / 0.0883 & $1.2\times10^{9}$ / $1.8\times10^{9}$ \\
275 & Primary & 3.792 & 2.16 & 2.18 & 0.506 / 0.113 & $4.8\times10^{8}$ / $1.4\times10^{9}$ \\
275 & Comparison & 3.521 & 2.08 & 2.08 & 0.506 / 0.135 & $4.8\times10^{8}$ / $1.2\times10^{9}$ \\
275 & Control & 16.612 & 7.63 & 7.62 & 0.153 / 0.281 & $6.3\times10^{8}$ / $9.3\times10^{8}$ \\
300 & Primary & 3.793 & 2.17 & 2.17 & 1.06 / 0.366 & $3.1\times10^{8}$ / $7.1\times10^{8}$ \\
300 & Comparison & 3.522 & 2.09 & 2.09 & 1.06 / 0.411 & $3.1\times10^{8}$ / $6.5\times10^{8}$ \\
300 & Control & 16.609 & 7.63 & 7.63 & 0.476 / 0.847 & $3.4\times10^{8}$ / $5.1\times10^{8}$ \\
325 & Primary & 3.794 & 2.17 & 2.17 & 2.14 / 1.1 & $2.1\times10^{8}$ / $4.0\times10^{8}$ \\
325 & Comparison & 3.523 & 2.09 & 2.10 & 2.14 / 1.16 & $2.1\times10^{8}$ / $3.7\times10^{8}$ \\
325 & Control & 16.604 & 7.63 & 7.57 & 1.37 / 2.37 & $1.9\times10^{8}$ / $2.9\times10^{8}$ \\
350 & Primary & 3.795 & 2.17 & 2.16 & 4.12 / 3.02 & $1.4\times10^{8}$ / $2.3\times10^{8}$ \\
350 & Comparison & 3.524 & 2.09 & 2.11 & 4.12 / 3.03 & $1.4\times10^{8}$ / $2.2\times10^{8}$ \\
350 & Control & 16.596 & 7.64 & 7.90 & 3.63 / 6.07 & $1.1\times10^{8}$ / $1.7\times10^{8}$ \\
\bottomrule
\end{tabular}
\par\smallskip
\begin{minipage}{0.97\linewidth}\scriptsize Optical constants are held at their 300\,K values. Control: best same-composition pair.\end{minipage}
\end{table*}

\section{Leakage--contrast trade-off}
\label{sec:s-pareto}

\begin{figure}[!htbp]
\centering
\includegraphics[width=0.62\textwidth]{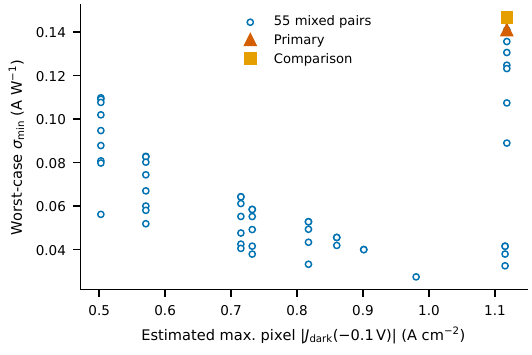}
\caption{Worst-case $\sigma_{\min}$ of all 55 mixed pairs versus the estimated leakage of the leakier pixel at $-0.1$\,V.}
\label{fig:s-pareto}
\end{figure}

To place all 55 optical pairs on a leakage axis without simulating each one, we fitted the simulated leakage per unit thickness of the five baseline pixels to the intrinsic density, $J/d\propto n_i^{0.739}$; the fit reproduces the five simulated values to within 14\,\% (\url{derived/pareto_model.json}). Figure~\ref{fig:s-pareto} plots the worst-case $\sigma_{\min}$ of each pair against the larger estimated leakage of its two pixels. The most strongly discriminating pairs all contain \tlbis{}, whose smaller gap gives it the largest intrinsic density; this is the price of using the composition whose band lies furthest towards 1310\,nm. Raising the gaps of both films together relaxes this trade-off (main text, Section~4.5, and Section~\ref{sec:s-gap}).

\section{Extended recovery analyses}
\label{sec:s-recovery}

Table~\ref{tab:s-recovery} summarises the non-negative inversion, the response to an unexpected 1490\,nm line and the three-line extension. The 1490\,nm row gives $\R^{-1}\mathbf r_{1490}$, the power that one unit of 1490\,nm light appears to contribute to each recovered channel. The three-line screen uses unity collection and a 5\,nm thickness grid, and reports nominal rather than worst-case singular values (\url{derived/nline.json}).

\begin{table}[!htbp]
\centering
\caption{Non-negative recovery and response to an unknown 1490\,nm line.}
\label{tab:s-recovery}
\footnotesize
\setlength{\tabcolsep}{3pt}
\begin{tabular}{l>{\raggedright\arraybackslash}p{0.13\linewidth}>{\raggedright\arraybackslash}p{0.13\linewidth}>{\raggedright\arraybackslash}p{0.15\linewidth}l}
\toprule
Design & Negative outputs & p95, linear (\%) & p95, non-negative (\%) & $\mathbf{R}^{-1}\mathbf{r}_{1490}$ \\
\midrule
Primary & 31 & 2.17 & 2.15 & 0.50, 0.65 \\
Comparison & 30 & 2.09 & 2.07 & 0.44, 0.77 \\
Control & 83 & 7.63 & 7.43 & -0.11, 1.01 \\
\bottomrule
\end{tabular}
\par\smallskip
\begin{minipage}{0.97\linewidth}\scriptsize Negative outputs: recovered components below zero out of 10,000 with the unconstrained inverse. Three-line extension (1310, 1490, 1550\,nm, unity collection): best mixed triplet $x$ = 0.00/0.35/0.55 at 10/65/15\,nm, $\kappa_2$ = 12.9, p95 = 6.2\,\%; best same-composition triplet $\kappa_2$ = 33.6, p95 = 14.2\,\%; $\sigma_{\min}$ advantage 2.12.\end{minipage}
\end{table}

\section{Doping series}
\label{sec:s-doping}

Sixteen further simulations (session 20261120-060953-3c50d1, script \url{data/new_scaps/scripts/r_doping.script}) vary the uniform donor density of both primary pixels from $10^{16}$ to $10^{19}$\,cm$^{-3}$ with all other inputs at the baseline. Each saved result file accumulates the tables of all earlier shots of the session; the values were read from the table of the corresponding shot (\url{data/new_scaps/extracted_doping.csv}) and processed by \url{code/a08_physics.py}. The $10^{16}$\,cm$^{-3}$ case reproduces the baseline to all printed digits. Free-carrier absorption was evaluated separately with a Drude term (in-plane electron mass from the first-principles curvature, mobility 25 or 1450\,cm$^2$\,V$^{-1}$\,s$^{-1}$); only the interband part of the absorption is counted as photocurrent.

\begin{table*}[!htbp]
\centering
\caption{Primary pair versus net donor density (SCAPS run 20261120-060953-3c50d1).}
\label{tab:s-doping}
\scriptsize
\setlength{\tabcolsep}{2.5pt}
\begin{tabular}{l>{\raggedright\arraybackslash}p{0.14\linewidth}>{\raggedright\arraybackslash}p{0.14\linewidth}ll>{\raggedright\arraybackslash}p{0.11\linewidth}>{\raggedright\arraybackslash}p{0.08\linewidth}>{\raggedright\arraybackslash}p{0.17\linewidth}}
\toprule
$N_D$ (cm$^{-3}$) & $R_A$ 1310/1550 & $R_B$ 1310/1550 & $\kappa_2$ & p95 (\%) & $|J_d|$ A/B (A\,cm$^{-2}$) & Auger (\%) A/B & $D^*_{\rm J}$ A/B (Jones) \\
\midrule
$1\times10^{16}$ & 0.2910 / 0.1605 & 0.2243 / 0.3865 & 3.79 & 2.17 & 1.06 / 0.366 & 27 / 55 & $3.1\times10^{8}$ / $7.1\times10^{8}$ \\
$1\times10^{17}$ & 0.2908 / 0.1604 & 0.2243 / 0.3865 & 3.79 & 2.17 & 1.07 / 0.364 & 28 / 55 & $3.1\times10^{8}$ / $7.2\times10^{8}$ \\
$1\times10^{18}$ & 0.2768 / 0.1547 & 0.2241 / 0.3860 & 3.90 & 2.26 & 2.66 / 0.383 & 78 / 58 & $1.9\times10^{8}$ / $6.8\times10^{8}$ \\
$1\times10^{19}$ & 0.1751 / 0.1147 & 0.1588 / 0.2648 & 4.73 & 3.96 & 5.56 / 2.64 & 97 / 97 & $9.2\times10^{7}$ / $2.0\times10^{8}$ \\
\bottomrule
\end{tabular}
\par\smallskip
\begin{minipage}{0.97\linewidth}\scriptsize $N_D=10^{16}$\,cm$^{-3}$ reproduces the baseline to all printed digits. Free-carrier absorption up to $4.5\times10^{19}$\,cm$^{-3}$ changes $\kappa_2$ by less than 1\,\% (Table~S10).\end{minipage}
\end{table*}

\section{Gap-consistent optics and electronics}
\label{sec:s-gap}

In the model the scissor that sets the gap also moves the interband band, so a change of gap must be applied to both the optics and the device. For each gap we rebuilt the optical constants, computed the responsivity of the fixed geometry, and multiplied it by the collection factor of the baseline SCAPS run (0.993--0.999). The dark current and $r_0$ were taken from the SCAPS gap series of Table~\ref{tab:s-cases}; they do not depend on the weak probe illumination. Table~\ref{tab:s-gap} lists all sixteen combinations.

\begin{table}[!htbp]
\centering
\caption{Gap-consistent optics and electronics: the scissor and the device gap move together.}
\label{tab:s-gap}
\scriptsize
\setlength{\tabcolsep}{3pt}
\begin{tabular}{ll>{\raggedright\arraybackslash}p{0.16\linewidth}ll>{\raggedright\arraybackslash}p{0.3\linewidth}}
\toprule
$E_g^A$ (eV) & $E_g^B$ (eV) & Band peak A/B (nm) & $\kappa_2$ & p95 at 10\,kHz (\%) & $D^*_{\rm J}$ A/B (Jones) \\
\midrule
0.15 & 0.10 & 1407 / 1214 & 5.10 & 39.1 & $3.1\times10^{8}$ / $1.5\times10^{7}$ \\
0.15 & 0.15 & 1407 / 1157 & 5.52 & 13 & $3.1\times10^{8}$ / $4.8\times10^{7}$ \\
0.15 & 0.25 & 1407 / 1547 & 3.79 & 1.78 & $3.1\times10^{8}$ / $7.1\times10^{8}$ \\
0.15 & 0.35 & 1407 / 1376 & 7.95 & 3.37 & $3.1\times10^{8}$ / $3.5\times10^{9}$ \\
0.25 & 0.10 & 1263 / 1214 & 2.98 & 24.4 & $2.2\times10^{9}$ / $1.5\times10^{7}$ \\
0.25 & 0.15 & 1263 / 1157 & 3.14 & 7.8 & $2.2\times10^{9}$ / $4.8\times10^{7}$ \\
0.25 & 0.25 & 1263 / 1547 & 2.49 & 0.521 & $2.2\times10^{9}$ / $7.1\times10^{8}$ \\
0.25 & 0.35 & 1263 / 1376 & 3.87 & 0.297 & $2.2\times10^{9}$ / $3.5\times10^{9}$ \\
0.35 & 0.10 & 1146 / 1214 & 79.59 & 452 & $2.9\times10^{9}$ / $1.5\times10^{7}$ \\
0.35 & 0.15 & 1146 / 1157 & 662.70 & 1.23e+03 & $2.9\times10^{9}$ / $4.8\times10^{7}$ \\
0.35 & 0.25 & 1146 / 1547 & 16.67 & 1.92 & $2.9\times10^{9}$ / $7.1\times10^{8}$ \\
0.35 & 0.35 & 1146 / 1376 & 28.98 & 0.902 & $2.9\times10^{9}$ / $3.5\times10^{9}$ \\
0.40 & 0.10 & 1100 / 1214 & 6.21 & 44.5 & $4.3\times10^{9}$ / $1.5\times10^{7}$ \\
0.40 & 0.15 & 1100 / 1157 & 5.56 & 12.6 & $4.3\times10^{9}$ / $4.8\times10^{7}$ \\
0.40 & 0.25 & 1100 / 1547 & 12.74 & 1.9 & $4.3\times10^{9}$ / $7.1\times10^{8}$ \\
0.40 & 0.35 & 1100 / 1376 & 4.74 & 0.137 & $4.3\times10^{9}$ / $3.5\times10^{9}$ \\
\bottomrule
\end{tabular}
\par\smallskip
\begin{minipage}{0.97\linewidth}\scriptsize Pixel A: $x=0$, 100\,nm; pixel B: $x=0.50$, 43\,nm. Responsivities from the rebuilt optics times the SCAPS collection factor; dark quantities from the SCAPS gap series. Noise: Johnson noise of each pixel in 10\,kHz.\end{minipage}
\end{table}

\section{Cavities and source detuning}
\label{sec:s-cavity}

The cavity screen places each film on a lossless fused-silica spacer (0--600\,nm, 10\,nm steps) over an ideal mirror, with film thicknesses of 10--100\,nm (5\,nm steps) and $\pm$2\,nm errors. With one spacer shared by both pixels, a mixed pair and a same-composition pair reach practically the same $\sigma_{\min}$; independent spacers add nothing for one composition (Table~\ref{tab:s-cavity}). The detuning analysis keeps the matrix calibrated at 1310 and 1550\,nm and evaluates the device at shifted wavelengths.

\begin{table*}[!htbp]
\centering
\caption{Resonant-cavity designs and laser-detuning tolerance.}
\label{tab:s-cavity}
\footnotesize
\setlength{\tabcolsep}{3pt}
\begin{tabular}{>{\raggedright\arraybackslash}p{0.34\linewidth}lllll}
\toprule
Design & $x_A/x_B$ & $d_A/d_B$ (nm) & Spacer (nm) & $\sigma_{\min}$ (A/W) & $\kappa_2$ \\
\midrule
Best mixed, shared spacer & 0.35/0.65 & 95/25 & 530 & 0.921 & 1.32 \\
Best same composition, shared spacer & 0.00/0.00 & 35/100 & 520 & 0.908 & 1.51 \\
Best same composition, two spacers & 0.00/0.00 & 40/100 & 510/520 & 0.908 & -- \\
\bottomrule
\end{tabular}
\par\smallskip
\begin{minipage}{0.97\linewidth}\scriptsize Film on a lossless silica spacer over an ideal mirror; $\pm$2\,nm film errors. Spacer tolerance of the best mixed design: worst-case $\sigma_{\min}$ 0.838, 0.645 and 0.424\,A\,W$^{-1}$ for $\pm$10, 20 and 30\,nm. p95 with a fixed calibration under laser detuning of $\pm$5/10/20\,nm: bare, primary 4.0/7.6/15.4\,\%; bare, control 9.2/13.2/24.6\,\%; cavity, mixed 1.3/2.7/5.6\,\%; cavity, same 2.0/6.2/19.7\,\%.\end{minipage}
\end{table*}

\section{Readout chain}
\label{sec:s-readout}

Table~\ref{tab:s-readout} gives the bandwidth at which the p95 error reaches 1 and 5\,\% for three generic amplifier classes, with the noise of Eq.~(4) of the main text integrated over a brick-wall bandwidth. The pixel capacitance follows from $\varepsilon_{0,zz}$ and the film thickness. The noise draws are the same as for the Johnson-only curve.

\begin{table*}[!htbp]
\centering
\caption{Transimpedance readout chain: bandwidth (kHz) at p95 = 1\,\% / 5\,\%.}
\label{tab:s-readout}
\scriptsize
\setlength{\tabcolsep}{2.5pt}
\begin{tabular}{>{\raggedright\arraybackslash}p{0.15\linewidth}>{\raggedright\arraybackslash}p{0.1\linewidth}>{\raggedright\arraybackslash}p{0.1\linewidth}>{\raggedright\arraybackslash}p{0.07\linewidth}lll}
\toprule
Amplifier class & $e_n$ (nV/$\sqrt{\rm Hz}$) & $i_n$ (fA/$\sqrt{\rm Hz}$) & $C_{\rm in}$ (pF) & Primary & Comparison & Control \\
\midrule
JFET input & 3 & 10 & 15 & 0.89 / 22.2 & 0.96 / 24.0 & 0.14 / 3.4 \\
bipolar, low $e_n$ & 1 & 1000 & 20 & 2.41 / 60.4 & 2.59 / 64.6 & 0.30 / 7.4 \\
precision CMOS & 5 & 1 & 10 & 0.38 / 9.6 & 0.42 / 10.6 & 0.07 / 1.6 \\
Johnson noise only & -- & -- & -- & 3.15 / 78.8 & 3.35 / 83.8 & 0.36 / 8.9 \\
\bottomrule
\end{tabular}
\par\smallskip
\begin{minipage}{0.97\linewidth}\scriptsize Feedback resistor 100\,k$\Omega$. Pixel capacitance $\varepsilon_0\varepsilon_{0,zz}A/d$: 69\,pF (100\,nm TlBiS$_2$) and 162\,pF (43\,nm, $x=0.50$). Current-noise density $i^2=4k_BT/R_0+4k_BT/R_f+i_n^2+e_n^2[(1/R_0+1/R_f)^2+(2\pi fC)^2]$ integrated over the bandwidth.\end{minipage}
\end{table*}

\section{Optical scenarios}
\label{sec:s-scen}

Table~\ref{tab:s-scen} collects the robustness of the composition advantage to the uncertainties of the computed optics: alloy-disorder broadening of $\varepsilon_2$, a stretch of the energy scale above the gap that reproduces the measured interband peak at $s=1.3$, gap anchor sets restricted to compositions with gaps of at least 0.2\,eV, and free-carrier absorption. The last row gives the best design when one geometry must serve all fifteen anchor and stretch scenarios at once.

\begin{table*}[!htbp]
\centering
\caption{Optical scenarios: robustness of the composition advantage.}
\label{tab:s-scen}
\scriptsize
\setlength{\tabcolsep}{3pt}
\begin{tabular}{>{\raggedright\arraybackslash}p{0.36\linewidth}ll>{\raggedright\arraybackslash}p{0.1\linewidth}l}
\toprule
Scenario & Best pair & Advantage & Mixed $>$ best same & Primary \\
\midrule
Disorder broadening 0 meV & 0.00/0.40 & 4.07 & 52/55 & 4 \\
Disorder broadening 25 meV & 0.00/0.35 & 4.16 & 51/55 & 4 \\
Disorder broadening 50 meV & 0.00/0.40 & 3.62 & 51/55 & 4 \\
Disorder broadening 100 meV & 0.00/0.45 & 1.94 & 37/55 & 2 \\
PBE energy stretch $s$ = 1.00 ($\varepsilon_2$ peak 2.01\,eV) & 0.00/0.40 & 4.07 & 52/55 & 4 \\
PBE energy stretch $s$ = 1.15 ($\varepsilon_2$ peak 2.27\,eV) & 0.00/1.00 & 4.34 & 43/55 & 3 \\
PBE energy stretch $s$ = 1.30 ($\varepsilon_2$ peak 2.53\,eV) & 0.20/1.00 & 4.17 & 49/55 & 50 \\
Anchors baseline, $E_g\geq0.2$\,eV & 0.40/1.00 & 3.04 & 35/36 & excluded \\
Anchors crystal V, $E_g\geq0.2$\,eV & 0.80/1.00 & 1.27 & 3/6 & excluded \\
Anchors +50 meV, $E_g\geq0.2$\,eV & 0.00/0.45 & 6.00 & 44/55 & 2 \\
Anchors $-$50 meV, $E_g\geq0.2$\,eV & 0.80/1.00 & 1.52 & 14/15 & excluded \\
Anchors film/film, $E_g\geq0.2$\,eV & 0.35/1.00 & 2.67 & 37/45 & excluded \\
Free carriers $1.0\times10^{16}$ cm$^{-3}$ & 0.00/0.50 (fixed) & -- & -- & $\kappa_2$ 3.779 \\
Free carriers $1.0\times10^{18}$ cm$^{-3}$ & 0.00/0.50 (fixed) & -- & -- & $\kappa_2$ 3.780 \\
Free carriers $1.0\times10^{19}$ cm$^{-3}$ & 0.00/0.50 (fixed) & -- & -- & $\kappa_2$ 3.785 \\
Free carriers $4.5\times10^{19}$ cm$^{-3}$ & 0.00/0.50 (fixed) & -- & -- & $\kappa_2$ 3.805 \\
Min--max design over 15 optical scenarios & 0.20/0.55 & -- & -- & $\sigma_{\min}$ 0.025 \\
\bottomrule
\end{tabular}
\par\smallskip
\begin{minipage}{0.97\linewidth}\scriptsize Advantage: best mixed over best same-composition worst-case $\sigma_{\min}$ (bare films, 10--100\,nm). Energy stretch $E\rightarrow E_g+s(E-E_g)$; $s=1.3$ places the main $\varepsilon_2$ peak of $x=0.50$ at the measured 2.5\,eV.\end{minipage}
\end{table*}

\section{Transparent contacts}
\label{sec:s-contacts}

\begin{table}[!htbp]
\centering
\caption{Transparent ITO contacts on both sides of the absorber.}
\label{tab:s-contacts}
\footnotesize
\setlength{\tabcolsep}{3pt}
\begin{tabular}{lllll>{\raggedright\arraybackslash}p{0.2\linewidth}}
\toprule
ITO (nm) & Design & $d_A/d_B$ (nm) & $\sigma_{\min}$ (A/W) & $\kappa_2$ & ITO absorption at 1550\,nm (\%) \\
\midrule
0 & Primary & 122/39 & 0.157 & 4.02 & 0.0 / 0.0 \\
0 & Comparison & 123/33 & 0.163 & 3.80 & 0.0 / 0.0 \\
0 & Control & 45/137 & 0.096 & 9.38 & 0.0 / 0.0 \\
10 & Primary & 125/40 & 0.162 & 4.00 & 0.8 / 0.7 \\
10 & Comparison & 126/34 & 0.168 & 3.79 & 0.8 / 0.9 \\
10 & Control & 46/140 & 0.101 & 8.96 & 0.7 / 0.6 \\
20 & Primary & 128/41 & 0.165 & 3.99 & 1.7 / 1.5 \\
20 & Comparison & 129/36 & 0.172 & 3.78 & 1.7 / 1.7 \\
20 & Control & 46/142 & 0.106 & 8.48 & 1.3 / 1.1 \\
50 & Primary & 136/44 & 0.170 & 3.94 & 4.5 / 3.6 \\
50 & Comparison & 137/40 & 0.178 & 3.74 & 4.6 / 3.9 \\
50 & Control & 48/148 & 0.122 & 7.06 & 3.4 / 3.1 \\
\bottomrule
\end{tabular}
\par\smallskip
\begin{minipage}{0.97\linewidth}\scriptsize Stack air/ITO/alloy/ITO/fused silica; ITO from operando ellipsometry (Minenkov et al.); absorber thickness re-optimised (10--150\,nm) for each ITO thickness; nominal $\sigma_{\min}$.\end{minipage}
\end{table}

\section{Reproducibility}
\label{sec:s-repro}

The deposit~\cite{Deposit} is organised as follows.
\begin{itemize}\raggedright
\item \url{data/archive/}: optical constants, raw dielectric functions, transfer-matrix and SCAPS inputs and outputs of the archived study, copied unchanged.
\item \url{data/cross_project/}: electronic-structure results from the companion first-principles study (topology, HSE06 gaps, slab affinities, DFPT permittivities) with their original archive paths.
\item \url{data/new_scaps/}: scripts, case definitions and extracted results of all 70 new device simulations.
\item \url{data/literature/}: benchmark values and the optical constants of Ge, InGaAs, InP, Si and ITO used in this work (refractiveindex.info, CC0), with their primary references.
\item \url{code/}: \url{a01_optics.py} (screen, mechanism, anchors), \url{a02_electrical.py} (device figures of merit and recovery), \url{a03_robustness.py} (Monte Carlo, tolerance, angle, crosstalk, temperature, bandwidth, three lines), \url{a04_figures.py}, \url{a05_tables.py}, \url{a06_theory_benchmark.py} (bound, benchmarks, comparison with measured TlBiSSe), \url{a07_cavity_contacts.py}, \url{a08_physics.py} (doping, free carriers, broadening, energy stretch, gap coupling, gap-safe and min--max designs, temperature optics, detuning), \url{a09_readout_stats.py}, \url{a10_figures_v3.py}, \url{a11_tables_v3.py}, and the multilayer solver \url{tmm_ml.py}.
\item \url{run_all.sh}: runs all scripts in order and compares the regenerated \url{derived/}, \url{tables/} and \url{figures/} files with the published SHA-256 manifest.
\end{itemize}
All random draws use fixed seeds (13101550 for the mixtures and noise, 13101551 for the Monte Carlo devices, 13101650--13101849 for the 200 noise draws of the confidence intervals). The only step that requires proprietary software is the SCAPS-1D simulation itself; its inputs and extracted outputs are included, so every downstream result regenerates without it.

\paragraph{Using measured optical constants} The optical constants enter through \url{data/archive/optics/optics_x*_ordinary.csv} (energy, $n$, $k$, $\alpha$). Replacing two of these files with ellipsometric data of deposited films and running \url{run_all.sh} re-optimises the thicknesses, the response matrix and every downstream figure of merit for the measured materials.

\renewcommand{\bibfont}{\raggedright}
\bibliographystyle{elsarticle-num}
\bibliography{references}